\documentclass[sigconf]{acmart}
\usepackage{booktabs, colortbl}
\usepackage{graphicx}  % for \resizebox
\usepackage{longtable} % for longtable support
\usepackage{graphicx}
\usepackage{verse}
\usepackage{arydshln}
\usepackage[stable]{footmisc}
\usepackage{tabularx}
\usepackage{booktabs}
\usepackage[most]{tcolorbox}
\usepackage{xcolor}
\usepackage{arydshln}

\usepackage{tikz}
\usetikzlibrary{
  arrows.meta,
  decorations.pathmorphing,
  decorations.markings,
  positioning
}
\usepackage{multirow}
\usepackage{array}
\usepackage{caption}
\DeclareUnicodeCharacter{2729}{\ensuremath{\star}}
\AtBeginDocument{%
  }

\definecolor{pggray}{gray}{0.96}
\definecolor{pgline}{gray}{0.75}
\definecolor{pgdark}{gray}{0.25}

\newcommand{\vish}[1]{\textcolor{black}{#1}}
\newcommand{\sharma}[1]{\textcolor{black}{#1}}

\copyrightyear{2027}
\acmYear{2027}
\setcopyright{cc}
\setcctype{by}
\acmConference[CHI '27]{Proceedings of the 2027 CHI Conference on Human Factors in Computing Systems}{May 10--14, 2027}{Pittsburgh, PA, USA}
\acmBooktitle{Proceedings of the 2027 CHI Conference on Human Factors in Computing Systems (CHI '27), May 10--14, 2027, Pittsburgh, PA, USA}
\acmDOI{10.1145/3856830.3875987}
\acmISBN{979-8-4007-3071-9/2027/05}

\usepackage{framed}

\begin{document}

%%
%% The "title" command has an optional parameter,
%% allowing the author to define a "short title" to be used in page headers.
\title{Post-growth Human--Computer Interaction: A Becoming}

%%
%% The "author" command and its associated commands are used to define
%% the authors and their affiliations.
%% Of note is the shared affiliation of the first two authors, and the
%% "authornote" and "authornotemark" commands
%% used to denote shared contribution to the research.

\author{Vishal Sharma}
\email{vishals@illinois.edu}
\orcid{0000-0001-9880-5883}
\affiliation{%
  \department{School of Information Sciences}
  \institution{University of Illinois Urbana-Champaign}
  %\city{Champaign}
  %\state{Illinois}
  \country{USA}
}

\author{Anupriya Tuli}
\email{anupriya@kth.se}
\affiliation{
\institution{KTH Royal Institute of Technology}
%\city{Stockholm}
\country{Sweden}
}

\author{Asra Sakeen Wani}
\email{asrasakeenwani@cunet.carleton.ca}
\orcid{0000-0001-9880-5883}
\affiliation{%
\department{School of Computer Sciences}
  \institution{Carleton University}
  %\city{Ottawa}
 % \state{Ontario}
  \country{Canada}
}

\author{Philip Engelbutzeder}
\email{philip.engelbutzeder@uni-siegen.de}
\orcid{0000-0002-9219-7327}
\affiliation{%
  \institution{University of Siegen}
  %\city{Siegen}
  %\state{NRW}
  \country{Germany}
}

\author{Hongjin Lin}
\email{hongjin_lin@g.harvard.edu}
\orcid{0000-0001-6207-2147}
\affiliation{%
  \department{School of Engineering and Applied Sciences}
  \institution{Harvard University}
  %\city{Cambridge}
  %\state{Massachusetts}
  \country{United States of America}
}

\author{Peter Gall Krogh}
\email{pkrogh@cc.au.dk}
\orcid{}
\affiliation{%
\department{Digital Design}
  \institution{Aarhus University}
  %\city{Aarhus}
  %\state{NRW}
  \country{Denmark}
}

\author{Karin Hansson}
\email{karin.hansson@sh.se}
\orcid{}
\affiliation{%XXXC
\department{Natural Sciences, Technology and Environmental Studies}
  \institution{Södertörn University}
  %\city{Stockholm}
  %\state{}
  \country{Sweden}
}

\author{Neha Kumar}
\email{neha.kumar@gatech.edu}
\affiliation{%
  \institution{Georgia Institute of Technology}
 % \city{Atlanta, GA}
  \country{United States of America}
  }

\author{Karla Badillo-Urquiola}
\email{kbadillou@nd.edu}
\orcid{0000-0002-1165-3619}
\affiliation{%
\department{Computer Science and Engineering}
  \institution{University of Notre Dame}
  %\city{Notre Dame}
  %\state{Indiana}
  \country{United States of America}
}

\author{Bonnie Nardi}
\email{nardi@ics.uci.edu}
\affiliation{%
\department{Informatics}
  \institution{University of California Irvine}
  %\city{Irvine}
  %\state{California}
  \country{United States of America}}

%%
%% By default, the full list of authors will be used in the page
%% headers. Often, this list is too long, and will overlap
%% other information printed in the page headers. This command allows
%% the author to define a more concise list
%% of authors' names for this purpose.
\renewcommand{\shortauthors}{Sharma et al.}

%%
%% The abstract is a short summary of the work to be presented in the
%% article.
\begin{abstract}

\vish{Researchers in HCI} are increasingly engaging with post-growth ideas, but the field remains deeply entangled with growth imperatives. We study how post-growth sensibilities circulate, take hold, and encounter resistance in HCI academic practice. Drawing on the lenses of political economy and rhizomatic thinking, we trace the forces that stabilize growth, the escape routes to enact alternatives, and the processes through which such routes are often recaptured by growth. We conceptualize this capture as a recursive cycle operating from inside HCI, and discuss ways for collective practices to disrupt it. We offer a diagnostic map to help scholars recognize growth's grip and identify opportunities for intervention in their own academic practice. We position Post-growth HCI as a practice of \textit{becoming}, repeatedly negotiated, captured, sustained, and reconfigured within the growth's structures it seeks to transform.

\end{abstract}



%%
%% Keywords. The author(s) should pick words that accurately describe
%% the work being presented. Separate the keywords with commas.

\maketitle

%%%% section1_intro.tex starts here %%%%

\section{INTRODUCTION}

Economic growth has placed unsustainable demands on the planet's finite resources, leading to the breakdown of multiple, interconnected crises of environmental degradation, social inequity, and economic inequality~\cite{hickel2020less,gerber_post-growth_2018,kallis_defence_2011,hickel_divide_2017}. Within human--computer interaction (HCI), researchers have problematized technology's engagement with growth~\cite{nardi_design_2019,abbing2021solar,van2025digital,engelbutzeder2025small}, orienting to \textit{Post-growth HCI}~\cite{sharma2023post,kuijer2024designing,10.1145/3757279.3788811}. However, embracing post-growth sensibilities may prove challenging when the field is deeply entangled with growth~\cite{sharma2024post,sharma2025sustainability,nardi_computing_2018}, % for example, its continual push to scale technology~\cite{larsen2022scaling,nardi_computing_2018}, its pursuit of user experience improvements that consume additional energy and resources~\cite{borning_invisiblemateriality_2020,nardi_computing_2018,sharma2023post}, and its innovation-oriented research driven by capitalist interests~\cite{tomlinson_suffering-centered_2020,blevis2019all}. 
and any attempt may risk being reabsorbed into dominant growth logics, even among scholars explicitly sympathetic and committed to them~\cite{sharma2024post,sharma2025advancing,sharma2025post}. In this paper, we examine (a) \textit{how post-growth sensibilities circulate within HCI, including where they gain traction and where they encounter resistance} and (b) \textit{how they might be cultivated from ``within'' the field}~\cite{wolf2022designing}.

To address the questions, we engaged HCI scholars in speculative exercises and in-depth conversations, inviting them to reflect on the frictions, compromises, and partial alignments involved in embracing post-growth in their practice. We drew on the lens of political economy to situate individual experiences within broader structures of funding regimes, evaluation practices, and institutional norms that condition \textit{why} growth holds in HCI~\cite{ekbia2016social,mansell2004political,mosco2011political,csikszentmihalyi2018space}. We used rhizomatic thinking to trace \textit{how} post-growth sensibilities emerge, circulate, and are captured within those structures~\cite{deleuze1988thousand,brailas2020rhizomatic,masny2016problematizing,masny2014disrupting,atkinson2008rhizomatic}.

We found that growth does not recapture post-growth sensibilities from outside; it does through the conditions that make escape from growth possible in HCI, for example, the urgency of ecological crisis accelerates research back into growth-compatible timelines. We conceptualize this reproduction as systemic and self-renewing, recognizing that the recursive cycle is neither inevitable nor entirely closed. We discuss the persistence of collective practices, reworking the conditions through which growth reproduces itself. Then to cultivate post-growth sensibilities in HCI, we connect other critical transformations that have been guiding HCI and unfolding through collective efforts of many scholars even under conditions of institutional capture. We conclude by offering a diagnostic tool that could allow HCI scholars to recognize their entanglements with growth and identify possibilities for intervention, individually and collectively, across different scales of impact\footnote{Growth is the organizing logic of our global economic order, within which our field and the larger discipline of computing are embedded. We do not claim to ``resolve'' it, and any framework claiming that would foreclose what it should instead hold open, mistaking a structural condition as a problem any single field could solve.}.

Our paper extends the Post-growth HCI agenda beyond normative critique toward a more situated understanding of the workings of growth and ways in which alternatives can---are made to---persist within and despite dominant imperatives~\cite{sharma2023post,kuijer2024designing,10.1145/3757279.3788811}. Instead of an endpoint or a fixed destination, we position Post-growth HCI as an ongoing process of \textit{becoming} (see~\cite{deleuze1988thousand,wellner2022becoming}) \vish{in which possibilities are repeatedly negotiated, captured, sustained, and reconfigured within the structures they seek to transform.} Our hope with the paper is to contribute to a collective effort to recognize and contest the conditions through which growth reproduces itself in HCI, while cultivating possibilities for post-growth in and through HCI.

\section{RELATED WORK}
We review the emerging scholarship on Post-growth HCI to position our paper's contribution. We present the lenses of political economy and rhizomatic thinking that informed our analysis. %: political economy, which provides a lens to attend to how power, labor, value, and institutional structures shape the conditions under which post-growth possibilities emerge or foreclose; and the rhizoanalysis, which provides a lens to highlight how ideas, practices, and constraints connect, diverge, and reconfigure across heterogeneous sites revealing tensions and opportunities to practicing post-growth in HCI. %Together, these orientations informed our analysis of post-growth possibilities in HCI. % presented in Section \ref{sec:findings}.

\subsection{Post-growth and HCI}
Extreme heat, catastrophic fires, widening inequalities, and many other crises are increasingly affecting our global society~\cite{anderson2012new,barnard2021world,bullard2007environmental,mohai2009environmental}. Researchers and policymakers have questioned economic growth as the underlying cause of these polycrisis~\cite{ripple2021world,barnard2021world,poderati2026losing,hickel2020less,kallis_defence_2011}.
Post-growth philosophy has emerged as an alternative oriented toward quality of life, ecological integrity, and social justice~\cite{schmelzer2022future,kallis_degrowth_2018,hickel2020less,jackson2021post}. It draws on and synthesizes intellectual traditions of \textit{degrowth}, which contends that wealthy nations must contract their economies to halt ecological harm~\cite{latouche_farewell_2009,hickel2020less,kallis_degrowth_2018}; \textit{post-development}, which challenges industrial development models, advocating for place-based approaches rooted in local capacities and indigenous ways of knowing~\cite{rist_history_2019,escobar_encountering_2011,ziai_post-development_2012}; and \textit{steady-state economy}, which envisions balance between human activity and ecological regeneration~\cite{daly_steady-state_1977}. %Together, these traditions inform a vision of society organized around ecological sustainability as a foundational goal, social justice and self-determination as guiding principles, and infrastructures decoupled from the imperatives of capitalist expansion~\cite{schmelzer2022future}. 
Post-growth suggests moving away from expansion to equitable redistribution, from production to reproductive labor and care, from individual accumulation to collective provisioning, and from standardized industrial models to approaches suited to local contexts and needs~\cite{hickel2020less,schmelzer2022future,jackson2021post}. Central to post-growth are values irreducible to economic metrics, including solidarity, sufficiency, conviviality, autonomy, care, and leisure~\cite{escobar_designs_2018,schmelzer2022future,jackson2021post,gerber_post-growth_2018}. %Post-growth, understood this way, is not an economic model; it is a civilizational shift to reimagine how societies might be organized in service of people, the present generation and those yet to come, as well as the planet.

%\subsection{Post-growth and HCI}
HCI is deeply engaged with economic growth~\cite{borning_invisiblemateriality_2020,nardi_computing_2018,scuri2022hitting,nardi_design_2019,sharma2023post}, as is evident through the field's ``constant need for novelty, the accompanying throw-away culture around consumer electronics, and the glorification of disruption''~\cite{borning_invisiblemateriality_2020}. To disengage, HCI researchers are increasingly orienting to post-growth thinking~\cite{nardi_design_2019,sharma2023post,sharma2025sustainability,kuijer2024designing,10.1145/3757279.3788811}. \citet{scuri2022hitting} urged the HCI community ``to identify the chains of the capitalist economy and to break free of them -- ensuring that HCI research contributes to the design/creation of a new form of economic system that spurs the regeneration of our economies, societies/communities and indeed the biosphere that manages our climate.'' \citet{sharma2023post} articulated the {Post-growth HCI} agenda, offering pathways to question the often-hidden assumptions of growth and nurture post-growth values. The agenda has been expanded through workshops~\cite{sharma2024post,sharma2025advancing}, panels~\cite{sharma2024sustainabilities,sharma2024nurturing}, and articles~\cite{sharma2025post,sharma2025challenging,sharma2025reflection,sharma2025sustainability}, nurturing an emerging community of practice. It has catalyzed critical inquiries, such as alternative sustainability personas~\cite{kuijer2024designing}, crisis narratives in computing supply chains~\cite{lin2025whose}, alternative technology consumption under capitalism~\cite{wu2025alternative}, and abundance as a design orientation~\cite{engelbutzeder2023surplus} (see also~\cite{van2025digital,engelbutzeder2025small,10.1145/3757279.3788811}). However, a critical question persists: \textit{how can post-growth be embraced in HCI when the field, and the larger computing discipline, remain structurally organized around growth?} We address the question by tracing the politics of engaging with post-growth in HCI practice.

\subsection{Analytical Lenses}
%We used the lens of political economy, which foregrounds \textit{why} growth is the unmarked default, and rhizomatic thinking, which explains \textit{how} post-growth is contested and negotiated in HCI. 

We used the lens of political economy and rhizomatic thinking, which perform complementary explanatory work. Political economy allowed a structural understanding of \textit{why} growth persists in HCI; rhizomatic thinking allowed a dynamic understanding of \textit{how} alternative orientations emerge, circulate, and are captured within and against that structure. \textit{The former asks why a structure holds, and the latter asks how movement happens. }We briefly describe the lenses and their application to our inquiry. 

\subsubsection{Political Economy}
The lens examines the distribution of money, power, and labor to understand how economic and institutional arrangements shape social relations~\cite{ekbia2016social,mansell2004political,mosco2011political,csikszentmihalyi2018space}. Ekbia and Nardi~\cite{nardi2017developing,ekbia2016social,ekbia2015political} introduced this lens to HCI to examine computing's economic and labor extraction. Integrating feminist perspectives into political economy, HCI researchers have analyzed labor dynamics, shedding light on visible and invisible forms of work performed by, e.g., Uber drivers~\cite{raval2016standing}, creative writers~\cite{sharma2023takes}, game developers~\cite{sharma2026beyond}, and health workers~\cite{ismail2022imagining}. Applications of political economy include examining \textit{power distribution}, i.e., how funding priorities shape what research is valued; \textit{knowledge production}, i.e., whose voices are centered in disciplinary discourse; \textit{labor and value creation}, i.e., how contributions are recognized; and \textit{institutional influence}, i.e., how capitalism, neoliberalism, and market logics shape HCI's focus on sustainability, development, and their intersection~\cite{sharma2025sustainability}. We extended the lens to examine how growth logics operate within HCI across different dimensions. %We attended to \textit{power distribution}, i.e., how funding priorities shape what research is valued; \textit{knowledge production}, i.e., whose voices are centered in disciplinary discourse; \textit{labor and value creation}, i.e., how contributions are recognized; and \textit{institutional influence}, i.e., how capitalism, neoliberalism, and market logics shape HCI practices and constrain alternatives. 
The lens helped to make visible HCI's entanglements with growth, enabling a deeper understanding of the challenges of practicing post-growth sensibilities. It allowed us to situate post-growth as a set of possibilities that emerge or foreclose under political-economic conditions governing HCI and the larger discipline of computing. 

\subsubsection{Rhizomatic Thinking.\footnote{Given the relatively limited engagement with the analytical lens in HCI, we elaborate on its conceptual vocabulary to make it accessible to readers and invite further encounters with the lens in HCI scholarship.}}\label{rhizomethinking}

\begin{quote}
``A rhizome connects any point to any other point\dots It is composed not of units but of dimensions, or rather directions in motion\dots proceed[ing] by variation, expansion, conquest, capture, offshoots\dots [It] pertains to a map\dots detachable, connectable, reversible, modifiable, and has multiple entryways and exits\dots [It] has no beginning or end; it is always in the middle, between things, interbeing, intermezzo. The tree is filiation, but the rhizome is alliance, uniquely alliance. The tree imposes the verb ‘to be,’ but the fabric of the rhizome is the conjunction, `and\dots and\dots and\dots' proceeding from the middle, through the middle, coming and going rather than starting and finishing.''\newline
    \hspace*{\fill}--\citet{deleuze1988thousand}
\end{quote}

\begin{figure}[!htbp]
\centering
   \includegraphics[width=0.85\linewidth, trim={25cm 80cm 20cm 40cm}, clip]{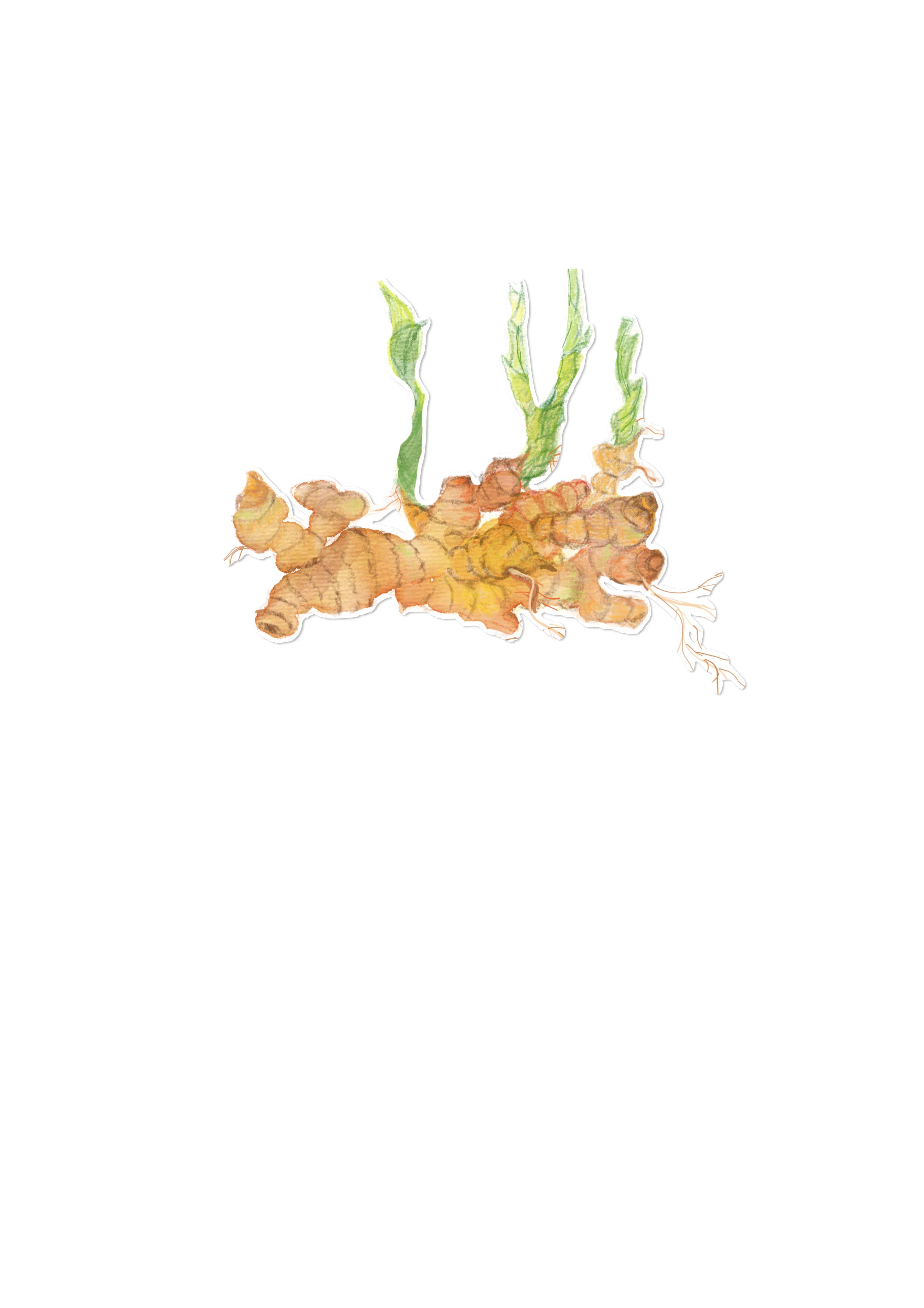}
\caption{A botanical rhizome as a visual entry point into rhizomatic thinking, evoking multiplicity, lateral connectivity, and nonlinear becoming. Illustration by Anupriya Tuli.} 
\Description{A hand-drawn illustration of a ginger rhizome, depicting an interconnected, horizontally extending underground stem with roots and green shoots emerging from multiple nodes.}
\label{fig:rhizome_sketch}
\end{figure}

In botany, a \textit{rhizome} refers to a horizontal, subterranean plant stem that grows laterally and produces roots and shoots from its nodes, as seen in plants such as ginger root, ferns, asparagus, and snake plants~\cite{raven2005biology}. As illustrated in \autoref{fig:rhizome_sketch}, new shoots emerge from multiple sites along the rhizome rather than from a singular organizing center. It grows through connections rather than following a single origin, hierarchy, or endpoint~\cite{deleuze1988thousand}. Networked infrastructures such as the internet are often described as approximating rhizomatic organization insofar as they operate through decentralized, non-hierarchical connectivity, enabling any node to connect to many others without passing through a single center of control~\cite{castells1996space,buchanan2007deleuze,hess2008reconsidering,stark1997rise}.

% %------------------------fig: Rhizome_illustration ----------
% %------------------------End of figure---------------------

\begin{table*}[!ht]
\caption{\sharma{A glossary of eight concepts from rhizomatic thinking used in this paper. }}
\Description{A two-column glossary of eight rhizomatic thinking of rhizome, plateau, assemblage, molar forces, molecular movements, territorialization, deterritorialization, and reterritorialization. The first column lists each concept and its analytical role, while the second provides a plain-language description. These concepts offer a vocabulary for understanding how assemblages are constituted, stabilized, disrupted, and reconfigured through ongoing relations and tensions.}
\resizebox{\textwidth}{!}{
\centering
\small
\renewcommand{\arraystretch}{1.35}
\begin{tabular}{@{}>{\raggedright\arraybackslash}p{3.5cm} >{\raggedright\arraybackslash}p{14.5cm}@{}}
\toprule
\textsc{\sharma{Concept}} & \textsc{\sharma{Description}} \\
\midrule

\textbf{\sharma{Rhizome}} \newline {\small\textit{\sharma{Foundational Metaphor}}}
&
\sharma{A way of understanding systems that have no single center, origin, or hierarchy. In a rhizome, any point can connect to any other, and change happens through relations rather than linear progression.} \\

\addlinespace[0.6em]

\textbf{\sharma{Plateau}} \newline {\small\textit{\sharma{Analytical unit}}}
&
\sharma{A sustained region of activity within a rhizome that neither builds toward a single climax nor resolves into an endpoint. Plateaus persist, overlap, and recur over time, holding tensions rather than resolving them.} \\

\addlinespace[0.6em]

\textbf{\sharma{Assemblage}} \newline {\small\textit{\sharma{Configuration}}}
&
\sharma{A temporary and dynamic configuration of practices, discourses, bodies, technologies, affects, and environments that together sustain a particular way of functioning or logic. Assemblages are not fixed structures; they hold together through ongoing relations and tensions.} \\

\addlinespace[0.6em]

\textbf{\sharma{Molar Forces}} \newline {\small\textit{\sharma{Structural}}}
&
\sharma{Relatively rigid, standardized, and stratifying elements of a system, such as institutional hierarchies, dominant metrics, formal procedures, or established norms. They stabilize practices and give assemblages coherence. }\\

\addlinespace[0.6em]

\textbf{\sharma{Molecular Movements}} \newline {\small\textit{\sharma{Affective}}}
&
\sharma{Small-scale, fluid, and often subtle shifts that circulate beneath formal organization. These include experimentation, resistance, and affective shifts that may unsettle or rework an assemblage.} \\

\addlinespace[0.6em]

\textbf{\sharma{Territorialization}} \newline {\small\textit{\sharma{Centripetal Stabilization}}}
&
\sharma{Processes through which an assemblage becomes stabilized. These occur when molar forces mark boundaries, reinforce norms, and produce coherence, often making particular practices feel natural, necessary, or inevitable. }\\

\addlinespace[0.6em]

\textbf{\sharma{Deterritorialization}} \newline {\small\textit{\sharma{Centrifugal Transformation}}}
&
\sharma{Processes that disrupt established assemblages. These occur when molecular movements question assumptions, experiment with alternatives, or refuse dominant logics, opening possibilities for change through \textbf{lines of flight}.} \\

\addlinespace[0.6em]

\textbf{\sharma{Reterritorialization}} \newline {\small\textit{\sharma{Recapturing or Restructuring}}} 
&
\sharma{Processes that settle deterritorializing movements into new assemblages, taking the form of recapturing into rigid \textbf{strata}, such as bureaucratic rules or hierarchies, or of forming altered or more productive assemblages. These occur when molecular movements are brought back under a stable, coded assemblage by molar force.} \\

\bottomrule
\end{tabular}
}
\label{tab:rhizoanalytic}
\end{table*}

As a ``generative lens''\footnote{An approach in design research that is used to spark new ideas, challenge existing assumptions, and explore \textit{what could be} instead of \textit{what is}. It shifts the focus from reactive problem-solving to proactive creation. See examples~\cite{gradivsar2022generative,haghighi2024ontological}.}~\cite{van2020philosophy,dixon2023design}, \textit{rhizomatic thinking} understands a rhizome as composed of multiple domains or overlapping \textit{plateaus}, which are sustained regions of activity that coexist and evolve over time~\cite{deleuze1988thousand,atkinson2008rhizomatic}. Within these plateaus, \textit{molar forces} establish and reinforce dominant arrangements, such as institutional hierarchies, evaluation metrics, and funding regimes. \textit{Molecular movements}, in contrast, are smaller shifts, experiments, and acts of resistance that may challenge these arrangements~\cite{deleuze1988thousand,atkinson2008rhizomatic}. These forces and movements operate within an \textit{assemblage}, which is a changing configuration of practices, ideas, and institutions that shape one another~\cite{deleuze1988thousand,atkinson2008rhizomatic}. Three processes alter assemblages \cite{deleuze1988thousand,atkinson2008rhizomatic}: \textit{territorialization} stabilizes existing arrangements by reinforcing established norms and practices; \textit{deterritorialization} unsettles these arrangements when actors question assumptions, resist dominant expectations, or experiment with alternatives, opening \textit{lines of flight} through which different possibilities can emerge, and; \textit{reterritorialization} occurs when these movements are absorbed back into established structures or take shape as new arrangements. These structures, or \textit{strata}, include relatively stable forms such as bureaucratic rules and institutional hierarchies. The processes can occur simultaneously and repeatedly, intensifying or constraining the others~\cite{atkinson2008rhizomatic}.  We provide \autoref{tab:rhizoanalytic} as a glossary for readers to revisit these concepts as they move through the paper.

%\vish{The concepts introduced may be dense. We provide a glossary in Table~\ref{tab:rhizoanalytic} for readers to revisit them as they move through the paper. }

\sharma{To understand the concepts, consider the broader HCI rhizome, and academic HCI as a plateau. Sustainable HCI (SHCI) is an assemblage of researchers, practices, institutions, and ideas concerned with the environmental consequences of computing~\cite{disalvo_mapping_2010,sharma2025sustainability}. Territorialization occurs as technological innovation and scalability become established norms for what constitutes legitimate research in HCI, reinforced by the molar forces of industry priorities~\cite{sharma2025sustainability}. Calls for repair, reuse, and sufficiency can be understood as molecular movements~\cite{blevis_sustainable_2007,jackson2014breakdown,sharma2023post}. These movements open lines of flight that deterritorialize established assumptions about what constitutes good design and technological progress~\cite{nardi_computing_2018}. However, sustainability efforts in HCI can be redirected toward familiar approaches, such as improving technological efficiency or encouraging individual behavior change, without questioning broader political-economic systems of production and consumption~\cite{knowles_this_2018,scuri2022hitting,sharma2023post,nardi2017developing}. Such reterritorialization can capture alternative commitments into strata, limiting their transformative possibilities. But reterritorialization may also stabilize altered configurations, such as research and evaluation practices, that recognize maintenance, repair, and sufficiency as legitimate scholarly contributions in HCI.}

%\sharma{The lens enabled us to understand social and institutional life as continually changing relations in which dominant arrangements coexist with attempts to transform them~\cite{deleuze1988thousand,atkinson2008rhizomatic,robinson2010rhizome,sureyya2025examining,lee2025rhizome}. It helps attend to the movements through which alternatives emerge, encounter resistance, sometimes become absorbed into existing arrangements, or lead to a change~\cite{sureyya2025examining,lee2025rhizome,atkinson2008rhizomatic}.}

Rhizomatic thinking has been used to examine phenomena that resist linear explanation, fixed boundaries, or singular causality as well as to sensitize researchers to multiplicity, emergence, and relationality in, e.g., organizational studies~\cite{sureyya2025examining,lawley2005deleuze}, information science~\cite{atkinson2008rhizomatic,robinson2010rhizome}, and design research~\cite{coyne2008net,ko2019rhizomatic,rovner2025rhizomatic}. 
%\vish{We employ rhizomatic thinking to examine how growth logics operate within HCI and how post-growth movements emerge, interact with, and potentially reshape them. We focus on the HCI academic plateau as a site.} We attend to the molar forces through which growth becomes territorialized, the molecular movements that open lines of flight, and the processes through which these openings are reterritorialized, recapturing within dominant growth arrangements \sharma{or stabilizing into new configurations.}
Within HCI and computing scholarship, researchers have engaged with concepts from rhizomatic thinking to understand collaborative music-making~\cite{swift2012becoming}, decentralized knowledge production and collective relations around computing systems~\cite{cafezeiro2014knowledge}, relational configurations within creative hubs~\cite{luik2018more}, and, more recently, relationality in community-collaborative research~\cite{tang2025research} and gender multiplicity in computing~\cite{rode2025reframing}. We extend these engagements by turning the lens toward the disciplinary organization of HCI, bringing rhizomatic thinking into conversation with political economy to examine the reproduction and contestation of growth as an organizing logic of the field. Taking academic HCI as a plateau of inquiry, we mobilize the interrelated concepts of rhizomatic thinking to trace movements between disciplinary stabilization and transformation. We attend to the molar forces through which growth becomes territorialized, the molecular movements that open lines of flight, and the processes through which these openings are reterritorialized, either through recapture within dominant growth arrangements or through stabilization into new, alternate configurations.

\section{METHODS}

%After approval from <the University's Name> Human Subjects Review Board, 
We conducted conversations with academic HCI scholars, approaching them as \textit{co-inquirers}. We call them  ``co-inquirers'' to signal their intellectual contribution and collective sense-making. %We treat their accounts as a window into how post-growth is negotiated among already invested scholars. %Instead of seeking consensus or resolution, these conversations foregrounded how post-growth sensibilities are being practiced and, at times, deferred within growth institutions. 

\begin{table*}[!ht]
\centering
\caption{\vish{Anonymized details of the 15 co-inquirers.}}
\renewcommand{\arraystretch}{1.1}
\resizebox{\textwidth}{!}{
\begin{tabular}{@{}llllll@{}}
\toprule
\textbf{Code} & \textbf{Gender} & \textbf{Experience} & \sharma{\textbf{Career Stage}} & \sharma{\textbf{Country}} & \textbf{Research Focus} \\ 
\midrule
CI-1  & F & 7+  & \sharma{Doctoral researcher}           & \sharma{India} & Development, disruption, crisis informatics, sustainability \\
CI-2  & F & 12+ & \sharma{Associate professor} & \sharma{Denmark} & Sustainability, more-than-human, energy consumption \\
CI-3  & M & 30+ & \sharma{Professor}             & \sharma{Denmark} & Interaction design, social innovation, aesthetics \\
CI-4  & F & 6+  & \sharma{Doctoral researcher}            & \sharma{USA} & Sustainability, reuse, recycling, electronic waste \\
CI-5  & F & 5+  & \sharma{Doctoral researcher}            & \sharma{USA} & Development, content moderation, misinformation \\
CI-6  & F & 2+  & \sharma{Doctoral researcher}             & \sharma{USA} & Climate action, AI for social good \\
CI-7  & F & 3+  & \sharma{Doctoral researcher}             & \sharma{Canada} & Privacy, data practices, financial inclusion \\
CI-8  & M & 5+  & \sharma{Post-doctoral researcher} & \sharma{Germany} & Sustainability, food sovereignty, fairness \\
CI-9  & F & 8+  & \sharma{Doctoral researcher}            & \sharma{USA} & Social media, AI/ML development, disinformation \\
CI-10 & F & 20+ & \sharma{Professor and chair} & \sharma{Australia} & Persuasive displays, autonomous vehicles, gestural interaction \\
CI-11 & F & 10+ & \sharma{Professor}  & \sharma{Sweden} & Crowdsourcing, crowd dynamics, citizen science \\
CI-12 & F & 12+ & \sharma{Associate professor} & \sharma{USA} & Sustainable design, tangible design \\
CI-13 & M & 7+  & \sharma{Post-doctoral researcher}            & \sharma{Germany} & Behavior analysis, human-AI collaboration \\
CI-14 & F & 7+  & \sharma{Post-doctoral researcher}            & \sharma{UK} & Sustainability, climate change, rebound effects \\
CI-15 & F & 6+  & \sharma{Assistant professor}            & \sharma{USA} & Data politics, repair, broadband, citizen science \\
\bottomrule
\end{tabular}
}
\label{tab:participants}
\Description{The table presents anonymized details for the fifteen co-inquirers who participated in this study. Each row lists a co-inquirer's code (CI-1 through CI-15), gender (F or M), years of experience in HCI, scholar type, and research focus areas. 12 co-inquirers identify as women and three as men. Experience ranges from 2 to 30 years. Scholar types include HCI Researcher (ten co-inquirers), HCI Researcher and Designer (three), HCI Designer (one), HCI Designer and Practitioner (one), with several also identifying as activists. Research focus areas span sustainability, development, AI, social media, privacy, design, and critical computing, with sustainability appearing as a focus area for approximately half the group.}
\end{table*}

\subsection{Data Collection}
The lead author used purposive sampling to recruit HCI scholars engaged in post-growth-oriented research~\cite{etikan2016comparison}. We invited scholars who had been involved with post-growth ideas through publications or related events (e.g., ~\cite{sharma2025advancing,sharma2024post,sharma2024nurturing,sharma2024sustainabilities}). We contacted 20 HCI scholars; 16 responded to our call. In June--July 2025, the lead author conducted 14 sessions with HCI scholars, combining speculative exercises with in-depth conversations to generate knowledge together. %We ran two additional sessions after reaching theoretical saturation~\cite{corbin2014basics} to confirm that no new insights emerged, for a total of 16 sessions. 
We ran two additional sessions after noticing resonance among the co-inquirers' reflections, for a total of 16 sessions; this recurrence suggests provisional sufficiency instead of exhaustion~\cite{masny2013rhizoanalytic}. All sessions were conducted virtually in English and lasted 45–60 minutes. We audio-recorded them for transcription purposes, after obtaining consent, and took extensive notes.  Co-inquirers' information is summarized in Table~\ref{tab:participants}. We present accounts from 15 sessions; one was excluded due to a recording failure.  

\sharma{Our co-inquirers represented different career stages and academic contexts, including six doctoral researchers, three postdoctoral researchers, and six faculty members at different ranks. They were based across India, Denmark, the United States, Canada, Germany, Australia, Sweden, and the United Kingdom. These differences are particularly relevant to our inquiry, as the institutional structures through which growth operates, and the possibilities for negotiating them, vary across academic systems and career stages.}

\begin{figure*} [!htb]
    \centering
    \fbox{%
    \parbox{\linewidth}{%
    \includegraphics[width=\linewidth]{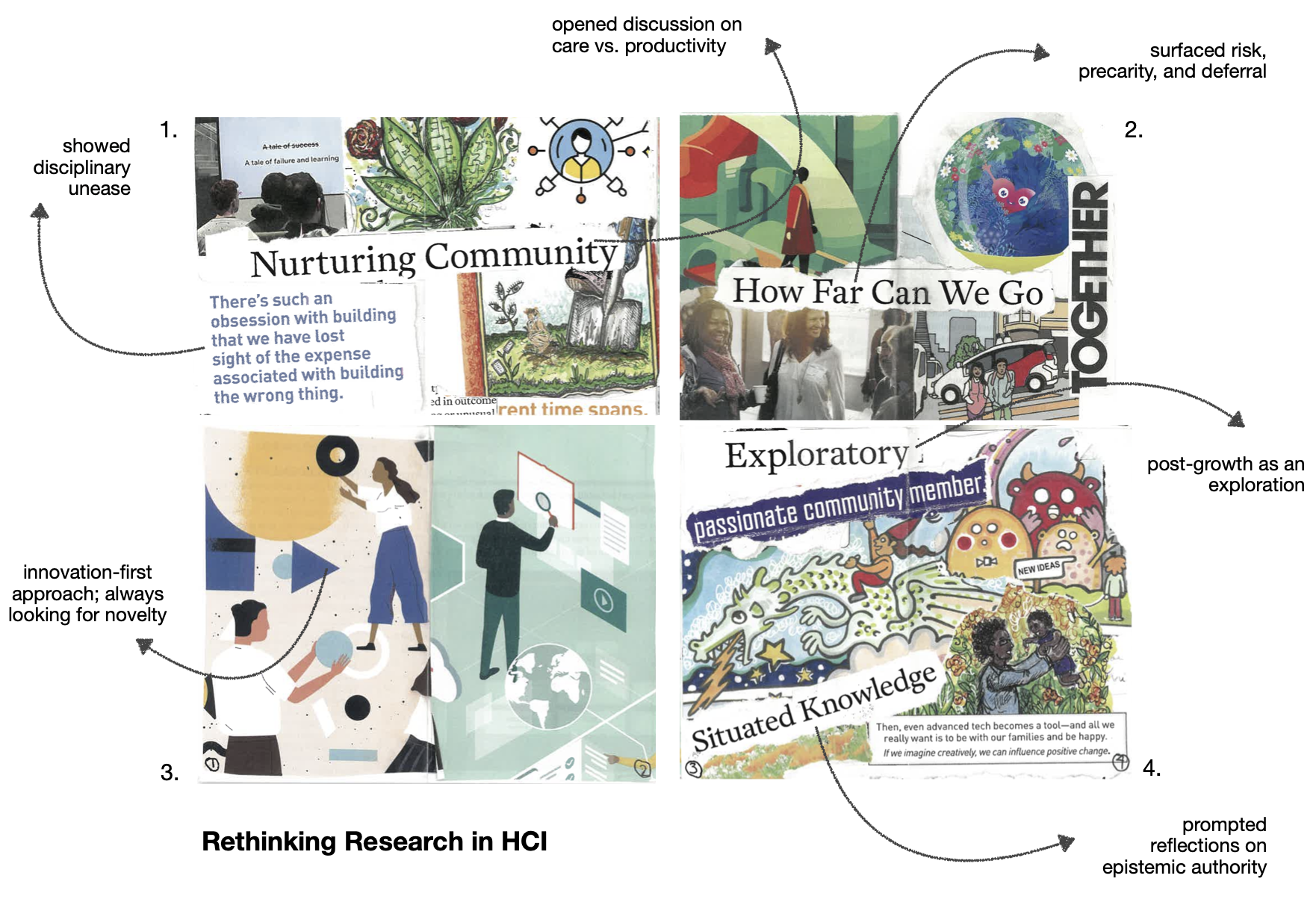}
    \setlength{\fboxsep}{10pt}
    }
    }
    \caption{A zine created by Atharva Mugalikar, Christina Bremer, Jasmine Lu, Jared Katzman, and Nino Migineishvili at the CHI 2025 \textit{Advancing Post-growth HC}I Workshop~\cite{sharma2025advancing}. Labeling is by the authors.} %We highlighted a few excerpts that indicate recurring points of engagement. We also provide a summary of insights surfaced to make our interpretive process transparent. in the CHI'25 Advancing Post-growth HCI Workshop~\cite{sharma2025advancing}
    \Description{The figure presents a zine created by a group of participants in the CHI'25 Advancing Post-growth HCI Workshop. We obtained consent to use it as a speculative probe. It highlights a few excerpts that indicate recurring points of engagement, including ``post-growth as an exploration.''}
    \label{fig:zine_annotated}
\end{figure*}

We started the sessions with a speculative exercise as post-growth orientations are yet to be stabilized practices that co-inquirers could describe from memory; asking about present-day experience risked eliciting the vocabulary and constraints of growth itself. We first facilitated \textit{deliberate visioning}~\cite{pernaa2017deliberative,coccossis2006deliberative} to surface co-inquirers' visions for post-growth futures, followed by \textit{backcasting}~\cite{quist2007backcasting,vergragt2011backcasting} in which co-inquirers worked from the futures to anticipate the strategies and barriers involved in realizing them. Prompts were tailored to each co-inquirer's career stage and positionality; for example, asking a junior scholar to imagine receiving a lifetime achievement award for post-growth contributions and reflect on what had made that work possible. We then used publicly available zines on Post-growth HCI\footnote{You can view the zines by clicking: \href{https://pghci.notion.site/collective}{\textit{Post-growth HCI Collective}}.}, created during the CHI'25 Advancing Post-growth HCI Workshop~\cite{sharma2025advancing}, as open interpretive artifacts that encouraged co-inquirers to respond to multiple articulations of post-growth in and through HCI (see Figure~\ref{fig:zine_annotated}); we also obtained creators' consent to use it as a speculative probe in our study. Finally, we conducted in-depth conversations to surface the specific challenges and opportunities co-inquirers face in practicing post-growth in their work. Our inquiry resulted in 270 pages of conversational accounts and 80 pages of notes.

\subsection{Data Analysis}
%Instead of applying predetermined coding schemes, we followed post-qualitative calls to ``thinking with theory''~\cite{jackson2022thinking}. This involved practices such as diffractive reading~\cite{du2022read}, in which we repeatedly read and re-read conversational traces alongside multiple theoretical lenses, including political economy and ecological systems theories, while attending to moments of resonance, tension, and surprise produced through each encounter. Rather than coding exhaustively, we focused on moments of ``data hotspots''~\cite{maclure2010offence} that arrested our attention, such as affective intensities, discomfort, or unexpected turns in co-inquirers' reflections. We wrote extensive analytical memos and fragments to explore emerging connections, treating writing itself as a mode of inquiry~\cite{pierre2017post}, through which insights emerged in the act of writing rather than preceding it.

We conducted an abductive analysis~\cite{thompson2022guide,vila2024abductive}, \sharma{informed by the lenses of political economy~\cite{ekbia2016social,mansell2004political} and rhizomatic thinking~\cite{deleuze1988thousand,drumm2024becoming}, alongside collaborative diffractive readings and writings~\cite{holbrook2018threads}.} By moving iteratively between empirical and theoretical accounts, \sharma{we developed interpretations of institutional reproduction extending beyond the experiences articulated by co-inquirers, while remaining grounded in the tensions and relationships across their accounts. }

The lead author began by reading the transcripts and conducting line-by-line open coding~\cite{baralt2011coding}, generating initial codes such as ``building a collective,'' ``strategic moderation,'' and ``seed-planting.'' \vish{These codes were developed from the co-inquirers' accounts instead of being predetermined by our analytical lenses, allowing us to first attend to the experiences, practices, and tensions they described. We then revisited the coded material through the lens of political economy~\cite{ekbia2016social,mansell2004political}, examining the accounts related to broader structures of power, labor, institutional value, and legitimacy.} \sharma{This reading helped us identify the forces that embed growth in academic HCI practice, including funding regimes, evaluation practices, and expectations of productivity.} Throughout this process, the lead author wrote analytical memos to trace emerging connections and patterns across conversations~\cite{charmaz2006constructing}.

\sharma{The lead author} subsequently engaged with the material through rhizomatic thinking~\cite{deleuze1988thousand,drumm2024becoming}, \sharma{tracing movements of territorialization, deterritorialization, and reterritorialization. This engagement involved returning to the coded accounts and analytical memos to examine the structures that sustained growth and the possibilities for departing from them and the conditions through which these departures were constrained or recaptured.} We paid particular attention to ``data hotspots,'' which were the moments of affective intensity, discomfort, or ambivalence that arrested our attention~\cite{maclure2010offence}; for example, ``scaling'' became a hotspot when a co-inquirer hesitated over whether participatory methods could remain relational when compelled to scale (Section \ref{epistemic}). \sharma{Reading this moment through our analytical lenses revealed a tension between commitments to participatory engagement and institutional expectations of scalability, where practices intended to redistribute power risked being drawn back into extractive relations. We moved iteratively between these moments, the broader conversational accounts, analytical memos, and theoretical concepts, allowing our interpretations to be revised and extended.}

\sharma{Instead of adopting rhizoanalysis as a methodological orientation within post-qualitative inquiry~\cite{jusslin2024supporting,pierre2017post}, we drew on rhizomatic thinking within our qualitative approach. This allowed us to work iteratively between co-inquirers' accounts and theoretical concepts, using political economy to situate the institutional conditions through which growth is reproduced and rhizomatic thinking to trace the movements through which post-growth possibilities emerge, circulate, and become reterritorialized.}

\vish{The lead author shared their preliminary analysis with participants who expressed interest in becoming co-inquirers at the end of the conversation sessions, when the opportunity to join as co-authors was extended.} \sharma{A group of co-inquirers engaged in collaborative \textit{diffractive readings}, which is an analytical practice of reading different perspectives through one another, attending to the differences, tensions, and new understandings that emerge through their encounters instead of seeking a unified interpretation~\cite{du2022read}. They initially read the transcripts through their distinct lived histories, disciplinary perspectives, and embodied knowledge. For example, some co-inquirers traced possibilities for disrupting growth imperatives across multiple scales.} We then collectively read our annotations through one another's, attending to where interpretations converged, clashed, or generated new insights.

This layered analytical encounter troubled and extended our initial understandings~\cite{st2021post}. \sharma{For example, the initial interpretation of deceleration as a material line of flight (Section \ref{material}) was complicated by reflections on career precarity (Section \ref{aspirationalstrata}). While slowing academic production could constitute a line of flight from growth imperatives, reading it through experiences of career precarity raised questions about who could afford to enact such resistance. Such encounters surfaced tensions and connections that might otherwise have remained obscured, helping decenter the lead author's interpretations and shaping our subsequent analysis.} 

\sharma{We extended this collective analytical inquiry into the writing stage, inviting the broader group of co-inquirers interested in joining as co-authors to engage with the emerging findings through \textit{diffractive writing}, which is an analytical practice that treats writing as a mode of inquiry through which situated understandings encounter and reconfigure one another~\cite{holbrook2018threads,rosvik2024unveiling}. Co-inquirers engaged with the written analysis through their own situated understandings, contesting certain interpretations, offering alternative readings, and attending to tensions that warranted further analytical attention. The findings thus continued to take shape through writing. Through their involvement in these interconnected practices of reading and writing, some co-inquirers became active co-investigators and joined as co-authors.}

\subsection{Positionality}
Authors are members of a global community of practice working in solidarity to advance Post-growth HCI. Instead of viewing our positionality as a source of bias to be minimized, we approach it as constitutive of the knowledge produced~\cite{haraway2013situated}, while recognizing a corresponding responsibility to make this situatedness explicit, as it emerges from within the community the research seeks to serve. We do not exist removed from the data~\cite{collins2020insider,ross2017account}. Echoing \citet{st2011post}, we are entangled with an entire assemblage of thinking, ``theorists, participants, conference audiences, friends and lovers, ghosts who haunt our studies, characters in fiction and film and dreams---and with our bodies and all the other bodies and the earth and all the things and objects in our lives---the entire assemblage that is a life thinking and, and, and\dots All those data are set to work in our thinking, and we think, and we work our way somewhere in thinking.'' It is from this recognition of entanglement that some co-inquirers subsequently joined as co-authors. We treat this collaboration as a \textit{shared milieu} of negotiation, making space to trouble and complicate interpretations even---and especially---when they are implicated in our collective commitments. 

\sharma{We are from different career stages, geographies, disciplinary boundaries, and academic systems. We are doctoral researchers, postdoctoral scholars, early-career faculty, and senior professors, affiliated with institutions in the United States, Germany, Denmark, Sweden, and India. Our backgrounds span computer science, information science, and interaction design, and research concerned with sustainability, global development, and social justice. Although some of us navigate growth expectations of publication and funding from relatively precarious positions, others have greater institutional security in guiding disciplinary conversations. Our differences complicated our understandings of how growth imperatives are experienced, negotiated, and resisted, and the possibilities we can imagine for furthering Post-growth HCI.}

\subsection{Limitations}
Our recruitment process was a deliberate choice with analytic consequences. Recruiting from within the Post-growth HCI community allowed us to access situated, reflexive accounts of what it feels like to navigate growth's grip from a position of critical commitment. Consequently, our study cannot speak to how growth is reproduced among scholars who are unaware of it or do not experience it as a constraint, nor to how the field's unmarked majority negotiates growth without naming it as such. We emphasize that the recursive cycle we theorize in this paper (\autoref{cycle}) is constructed from a more growth-aware vantage point within the HCI rhizome. %Future work might productively slice the same questions through researchers positioned differently — those who embrace growth logics unreflectively, or those who resist them without the vocabulary of post-growth — to surface what this study, by design, cannot see.

%We acknowledge the limitations of insider inquiry, including the potential to reinforce shared assumptions or privilege the community's own narratives. To mitigate them, we remained accountable to disagreement, ambivalence, and internal critique~\cite{suchman2007human,collins2020insider,ross2017account}. 

%Our positionality shaped how we asked questions and how we responded, including the tensions that felt real, the political stakes that felt urgent, and the opportunities that felt achievable. 

%%%% section3_methods.tex ends here %%%%

%%%% section4_findings.tex starts here %%%%

%\section{ENTANGLED INSIGHTS}\label{sec:findings}
\section{MAPPING ENTANGLEMENTS}\label{sec:findings}
We present entanglements in which post-growth sensibilities are contested and negotiated within the HCI academic practice. We trace growth assemblages, follow the lines of flight, and examine ways in which the flight is recaptured to growth imperatives. %These insights connect, vibrate, and pull apart across the heterogeneous sites of HCI practice, sometimes stabilizing existing arrangements and at other times unsettling or reconfiguring them, highlighting the dynamism, complexity, and messiness of post-growth becoming.
We occasionally pause to surface connections across insights via \textit{Rhizome Notes}, encapsulated in boxes; they are sideways gestures, highlighting how the same practice reappears across sites. %They are invitations to trace threads across registers.

\subsection{What Holds Growth?}\label{sec:growthassem}
%We attend to the molar forces that render growth the unmarked default in HCI. This rendering happens through two entangled domains via which territorialization repeatedly operates.

We attended to the molar forces that rendered growth the unmarked default in HCI, happening through two entangled domains. The first concerned legitimacy, where growth determined which questions can be asked, which contributions count, and who gets to participate in producing knowledge. The second concerned the institution, where growth was sustained through the infrastructures of funding, industry partnership, and evaluation that organize academic life. We separated them, but in practice, they entangle; for example, what gets funded shapes what gets published. %which shapes who gets hired. %They produce the conditions under which growth reproduces itself as the only available path.

\subsubsection{Territorializing Legitimacy}\label{epistemic}
The growth assemblage operated by standardizing which questions can be asked, which answers count, and who gets to participate in HCI.

\paragraph{Techno-solutionism as the Disciplinary Norm}
Co-inquirers described a persistent tech-first pattern in which technological artifacts served as an implicit criterion for legitimate HCI contributions. Through this mechanism, research became territorialized around the expectation that technological intervention is the primary site of impact. This process occurred even when problems were fundamentally structural, rendering a technological ``solution'' ineffective. This techno-solutionist orientation constrained the research questions that could be asked and the forms in which responses were expected to be given. CI-1 captured this territorializing pressure, noting, \textit{``I am guilty of writing papers or fitting into spaces where I do talk about having tech solutions, because these} [HCI academic] \textit{systems that we are in do not accept otherwise.''} For co-inquirers, the problem was, what CI-1 described as, \textit{``having everything flavored and peppered with tech''}, which they viewed as a compulsion to \textit{``technologize''} that forecloses other, alternative modes of impactful, often non-technical responses. When attempts to deterritorialize from techno-solutionist imperatives, such as HCI research on technology non-use or refusal~\cite{satchell2009beyond,baumer2015importance}, were supported, co-inquirers found these efforts often reterritorialized by core computing logics of scale and novelty. CI-5 narrated this struggle, saying:
\begin{quote}
    \textit{``Even when we talk about working with people or participatory design, we still couldn't get out the impetus of scaling up things\dots or novelty. We adopted some of the cool parts and take self-pride in things like doing more human-centered, human-in-the-loop, but we still kept some of the logics of novelty and scaling up.''}
\end{quote}
These logics produced what CI-5 termed \textit{``patching,''} i.e., incremental interventions that address surface symptoms while leaving the molar structures of growth intact. Within this productivity loop, research became a self-perpetuating cycle of \textit{``another intervention, another paper''} (CI-5), leading to the sustainment of a growth-compatible rhythm.

%Epistemic legitimacy was attached to interventions that remained compatible with dominant expectations of novelty and productivity.

\paragraph{Scalability as Gatekeeping}
The territorializing mechanism extended to the ways HCI assigned value through scalability. Co-inquirers emphasized scalability operating as a molar gatekeeping mechanism, thereby delegitimizing work that is situated, small-scale, or deliberately \textit{``un-scalable.''} CI-4, whose research focused on e-waste, described, \textit{``When I talk about my work, one of the main questions is `how does this scale?' \dots It is a kind of presumption, if it doesn't scale, then it's not going to be valuable. It has to scale in order for it to be valuable.''} This imperative established wide deployment as a primary criterion of epistemic legitimacy, which also led some co-inquirers to question, as CI-4 asked, \textit{``when you build new technologies and stuff\dots} [Why does] \textit{it get legitimacy from the idea that it can be widely deployed?''} The scaling imperative resulted in the capture of participatory commitments, transforming relational engagement into data extraction. CI-5 highlighted this shift as a loss of the \textit{``human touch,''} positing:
\begin{quote}
    \textit{``Whatever we came up with, closely working with 20 people, now, we want to make it available to everyone? \dots When you are trying to reach out to probably 22,000 people, which is like 1,000 times more, it's no longer possible to keep that human-centered touch in a way that's participatory. The only way we can still have human feedback is by getting data from them, which goes back to collecting more data from the people.''}
\end{quote}
%Thus, the molar requirement of scale reterritorialized human-centered design within the extractive logics it sought to resist.%~\cite {hanna2020against}

%\paragraph{AI Hype as Territory} 
\paragraph{The AI Hype Cycle as Epistemic Exclusion}
Although techno-solutionism determined what form a contribution must take and scalability determined how far it must travel, the AI hype cycle determined who can make contributions. 

%~\cite{sharma2025challenging,sharma2025sustainability} and outside~\cite{frank2022aiseason,floridi2024aihype,rudolph2025hype}. 
Co-inquirers viewed the AI hype as a force that has homogenized the research landscape in HCI and computing, more broadly. Reflecting on this perceived inevitability, CI-4 narrated, \textit{``AI has been talked about as inevitable.} [as if] \textit{This is the direction of growth for technology, and we need to accept it.''} Co-inquirers critiqued the resulting ongoing \textit{``LLM-ification''} of the field, where the pressure to remain relevant forced a homogeneity that erased the \textit{``interdisciplinary vibe''} of HCI. They connected these dynamics to broader questions about whose work gets valued in HCI, asserting, \textit{``it's like the D.O.C. punk song: the harder, better, faster, stronger item is, gets the focus or popularity. And right now, that's AI''} (CI-5). Then, epistemic legitimacy was concentrated around a single AI technological trajectory that reorganized the field's priorities and foreclosed alternative orientations. CI-5 further observed this dynamic in reshaping the field's broader composition, sharing, \textit{``I was seeing all the job talks in my own institution. Eight out of 12 candidates were talking about LLMs. It's kind of getting homogeneous, and we are not getting that interdisciplinary} [of HCI] \textit{vibe anymore.''} As legitimacy became concentrated around AI, scholarly attention, hiring, and resources were increasingly redirected toward AI. %CI-15 emphasized:
%\begin{quote}
 %   \textit{``We give too much energy and power both in the literal and metaphorical sense to whatever the big} [tech] \textit{players are, and we just ignore anything else that is happening\dots if people like us, who care about maybe the smaller communities} [non-AI research] \textit{don't get funding or don't do anything, then those smaller communities will continue to face marginalization.''}
%\end{quote}

%Thus, legitimacy becomes attached to technological novelty, wide deployment, and alignment with dominant technological trajectories, while alternative orientations become progressively more difficult to articulate, recognize, and sustain within the field.

%In these accounts, the AI hype cycle exemplifies how the growth assemblage stratifies the field, channeling attention toward market capture while starving the alternative orientations that exist at the margins. Co-inquirers noted that HCI's long-standing commitments to innovation and to make lives \textit{``easier''} (CI-9) through technology produced the growth assemblages. Although the field has expanded to address values aligned with post-growth (e.g., care and leisure), CI-9 reflected that \textit{``We still don't have the tools or pathways to meaningfully incorporate post-growth into mainstream HCI\dots whether pedagogically, practically, or methodologically.''} Alternative orientations, with their emphasis on sufficiency, slowness, and care, then struggle to register within this assemblage. 

\begin{tcolorbox}
The territorializing mechanisms are not confined to legitimacy. They also determine the researcher's viability. A scholar whose work resists technological intervention, refuses scale, or operates outside AI's pull becomes less legible within the field's hiring markets. These mechanisms later, in our findings, manifest as aspirational pressures, shaping which commitments can be voiced, deferred, or quietly abandoned to remain professionally survivable. Growth is reproduced through the slow reshaping of what those values are permitted to look like in practice.
\end{tcolorbox}

\subsubsection{Territorializing the Institution}\label{institution}
We turn to the institutional infrastructures through which growth commitments were sustained. %Co-inquirers described the funding regimes, industry partnerships, and evaluation practices that repeatedly stabilize growth in HCI.

\paragraph{Funding Regimes as Epistemic Filters}
The growth assemblage operated through {funding regimes}, which shaped what research was resourced and could be imagined as fundable, thereby delimiting the projects that could be pursued. Co-inquirers described navigating grant systems that privilege legibility to market logics and national competitiveness. CI-10 reflected on the repeated failure to secure funding for a more-than-human design project, noting that the funding decisions hinged on an epistemic ordering of value:
\begin{quote}
    \textit{``We started working on} [more-than-human] \textit{and submitted the grant in 2018. It wasn't funded. We submitted it again the following year still wasn't funded \dots it was hard to make a strong case, to link it to the national interest\dots because the funding is essentially taxpayers' money and what is of value for the taxpayer at the end of the day. So} [more-than-human] \textit{is still a bit of a difficult argument to make, or an argument that is not necessarily accepted by the funding bodies \dots compared to, e.g.,  building autonomous vehicles.''}
\end{quote}
By repeatedly rewarding particular research trajectories while withholding support from others, funding infrastructures reproduced institutional priorities that made some research futures possible while making others difficult to pursue. 

\paragraph{Industry Partnership as Academic Capture}
The institutional mechanism extends to the ways in which HCI is entangled with the technology industry. Co-inquirers described an increasing dependence on industry partnerships in HCI, which constrained the kinds of questions that could be pursued, how, and where. This dependency reflected the structurally embedded relationship between computing research and commercial technology development, through which academic agendas were routinely reterritorialized to corporate interests~\cite{sharma2023post,nardi_computing_2018,tomlinson_suffering-centered_2020}. %Industry partnerships reinforced institutional expectations about which research trajectories appear timely, valuable, and professionally worthwhile. 
Questioning growth would then entail challenging or reworking these industry logics, a difficult task, according to many co-inquirers. CI-9 explained:
\begin{quote}
    \textit{``I am not sure how well I can pursue them} [post-growth ideas] \textit{if I end up working in the industry. I think there is an incentive to make use of AI in work practices as part of product features. I am not sure if the reception for working on} [post-growth] \textit{would be great, so I would be hesitant to pursue it. Even if I did pursue it, I would fear backlash from the organization }\dots [because they would be against] \textit{the goals and the priorities of the organization} [e.g., profit maximization].''
\end{quote}
These dynamics reverberated through academia via the AI hype cycle, we noted previously. Industry priorities recursively reorganized academic agendas, siphoning attention, resources, and institutional capacity to reinforcing commercially aligned trajectories in HCI.

\paragraph{Evaluation Practices as Productivity Proxies}
Finally the growth assemblage operated institutionally through {routine evaluation practices,} such as publication counts and impact scores, that served as productivity proxies. These proxies created tensions for co-inquirers following research orientations that resisted constant expansion. CI-1 articulated, \textit{``if you have to systemically survive in institutions\dots you just have to fit into those narrow narratives to get those metrics, to have your paper accepted, to get that grant, to have that funding\dots''} These pressures extended to conference models which embraced growth through rising submission numbers, expanding tracks, and increasing attendance; also noted by \citet{sharma2025sustainability}. In particular, early-career scholars described intensifying expectations around productivity, especially during doctoral training. CI-5, a doctoral researcher, observed that the pace of doctoral training has intensified in terms of how much to produce during a PhD, telling us, \textit{``People used to have 5 papers to graduate, but now you see 15 papers or more.''} Rewarding publication output, funding success, and continual productivity led to the capture of academic time and labor while leaving limited space for co-inquirers to conduct the slower forms of inquiry. 

\subsection{What Opens Post-growth?}
%We trace the lines of flight via which post-growth sensibilities leak through and partially reconfigure the growth assemblage in HCI. %If the growth assemblage operates through molar stabilization, then lines of flight mark molecular moments of escape, redirection, and becoming otherwise. These movements are neither singular nor linear. They unfold across interconnected temporal, relational, material, and epistemic lines of flight, often overlapping, contradicting, and reinforcing one another.

We now follow the movements that loosen growth's grip. These are lines of flight through which post-growth sensibilities leak into HCI practice, find footholds, and partially reconfigure what the field can attend to and value. %We identify four such movements, operating at different scales of academic life. %\textit{temporal}, using academia and pedagogy as a slow-burning holding space for alternative orientations; \textit{relational}, building solidarity and shared vocabulary to redistribute the risk of critical commitment across many careers; \textit{material}, enacting post-growth through small practices of deceleration and restraint that refuse growth's rhythms from within everyday research life; and \textit{epistemic}, challenging the privileging of novelty by reorienting HCI toward memory, maintenance, and long-term consequence.

\subsubsection{Academia and Pedagogy as Temporal Line of Flight}
Co-inquirers viewed academia as a temporal holding space in which post-growth orientations can be protected and kept in circulation until they become actionable. The field's attentiveness to context, culture, and consequence affords permission to question the growth assemblage. CI-13 highlighted that the field's reflexive capacity allows it to surface the hidden costs of technologies, narrating:
\begin{quote}
    \textit{``AI consumes a lot of water and electricity, and there should be other priorities about how these resources are distributed globally. Large language models also have cultural impacts we are not fully aware of, like ignoring Global South cultures or making culture more homogeneous. HCI has a position, and we are positioned to guide this development in a more reconciled way, with other disciplines, cultures, countries, and people.''}
\end{quote}
This positioning functions as a molecular intervention, expanding HCI's epistemic boundaries. CI-3 noted, \textit{``We need to invite in disciplines like political economy and systems theory not just to critique, but to bring in criteria and methods for evaluating what’s going on that we don't yet have.''} Such engagements, however, require time and were seen by the co-inquirers as essential for developing new evaluative criteria capable of grappling with systemic change.

In co-inquirers' accounts, pedagogy was the primary mechanism through which the temporal holding operated. They called for curricular interventions that engage with post-growth ideas, arguing that alternative economic imaginaries and systems-level thinking should be integral to HCI education. However, they acknowledged a persistent tension between cultivating critical perspectives and the molar reality of growth-oriented labor markets, as CI-10 asserted:
\begin{quote}
    \textit{``Teaching has such a massive impact. But students are also faced with reality when they apply for jobs. They need the right profile for what employers are looking for. If you teach only this amazing post-growth future, there’s a risk of a reality shock. So it’s about preparing them for the real world, while also helping them be strategic about bringing different perspectives into it\dots''}
\end{quote}
Co-inquirers framed pedagogy as a preparatory enactment that equips students to recognize growth logics and intervene from within. CI-2 described this work as \textit{``seed-planting.''} The classroom acted as a site of molecular becoming, where education cultivated dispositions that may become actionable years later as students navigate their professional trajectories.

\subsubsection{Solidarity and Shared Vocabulary as Relational Line of Flight}
Co-inquirers framed post-growth as a collective endeavor, emphasizing a shift from the molar logic of individual excellence to scholarly solidarity. According to them, this relational line of flight operated through the ongoing rhythm of academic life, fostering shared spaces in which alternative values could be collectively legitimized. Community-building emerged across the accounts as a crucial site for cultivating agents of change, where scholars can provide one another with intellectual and emotional sustenance. The strength of such collectives, co-inquirers emphasized, lay in their capacity to hold diverse ideas in tension. CI-2 said, \textit{``Having these conversations with different people who may have different ideas about how to deal with it is a strength. Finding that collective within HCI is important, because that’s where you can learn a lot.''} For many, these collectives functioned as a deterritorializing force against the dominant culture of competition in HCI academia. CI-6 reflected on how participating in post-growth workshops signaled a shift in legitimacy, saying, \textit{``The workshops at CHI made it really clear that this work is valued and supported even though there is still a lot more to do to change the culture, funding structures, curriculum, and dominant narratives in computing.''} Consequently, the relational lines of flight depended on repeated engagement over time. For a line of flight to remain effective, it must sustain a consistent ``molecular vibration'' that resists being reabsorbed into the status quo~\cite{deleuze1988thousand}.

Such solidarity, however, was enabled by a prior capacity to recognize one another across the dispersed sites of HCI practice. Crucial to this collective becoming was the development of a shared vocabulary. Co-inquirers argued that without a common language, post-growth orientations remain fragmented and unnamed, making it difficult for scholars to recognize their own affinities. In rhizomatic thinking, the lack of a shared terminology prevents the formation of a \textit{collective assemblage of enunciation}, i.e., the ability for a group to speak and act as a unified (though non-hierarchical) force~\cite{humphreys2013rhizomatic}. CI-9 articulated how this silence obscures potential alliances, positing, \textit{``I am not sure how many people are familiar with the term `post-growth.' For all you know, they might actually be working on research agendas that are more aligned with post-growth\dots I think we need that common language to recognize\dots''} By developing this shared vocabulary, scholars can create the conditions through which dispersed molecular movements become recognizable to one another. In doing so, relational work transforms often-hidden movements into a visible, interconnected network of solidarity to effectively navigate the growth assemblage.

\begin{tcolorbox}
Solidarity redistributes risk, but it does not dissolve it. A shared vocabulary makes post-growth-oriented scholars recognizable to one another and to the institutions that evaluate them. The collective visibility that shelters molecular commitments also surfaces them as targets for the ``activism not scholarship'' dismissal that reterritorializes critical work as partisan rather than rigorous. 
\end{tcolorbox}

\subsubsection{Deceleration and Restraint as Material Line of Flight}\label{material}
The third line of flight operated at the material scale, emphasizing small, tractable interventions through which scholars can enact post-growth within their sphere of practice. Co-inquirers framed this orientation as a series of \textit{``one percent shifts''} (CI-10), which are evolutionary movements that focus on aspects of practice within an individual's immediate control. This orientation functions as a molecular deterritorialization, finding small openings within the growth assemblage through which alternative values can be enacted. A primary material intervention involved decelerating the publication machine to reclaim research as a site of care and joy, which, according to co-inquirers, was a direct refusal of the output-driven territorialization. For example, CI-6 articulated this move toward quality over volume, declaring:
\begin{quote}
    \textit{``We need to publish less. The rate of publication is putting so much pressure on everyone to produce that it takes away a lot of joy from doing research. I often reflect on why I am doing HCI research. A big part of it is because I think HCI is a really thoughtful discipline that tries not to keep humans and non-humans out of the loop in thinking about designing technologies. But I sometimes wish that we could give that process time, which I find to be challenging, so that our research is not oriented towards output, but quality and process.''}
\end{quote}
Co-inquirers argued that this slowing down was a revaluation of the forms of work that acceleration routinely obscures. Post-growth practice required different rhythms for building trust and performing often-unrecognized \textit{``backend''} labor of, e.g., community building (CI-7). These forms of relational work were difficult to capture in molar productivity metrics, which is why they were often rendered invisible. Yet co-inquirers consistently described this work as foundational for sustaining post-growth. From a rhizomatic perspective, it is these often-invisible practices that may create the thick, durable connections necessary for a non-extractive HCI.

The material line of flight also operated through restraint, with co-inquirers emphasizing the importance of recognizing when technology is \textit{not} the solution. They cautioned against the molar compulsion to technologize human care in pursuit of novelty, arguing instead for mundane, low-tech interventions that are often undervalued in research cultures oriented toward technical sophistication. For CI-15, the most impactful work frequently involved \textit{``stepping back''} to question whether a problem was technological at all. This shift required moving away from computing's solutionist ethos toward a more humanistic orientation that questions whether fulfilling user needs through additional technology is always desirable. It also entailed a redistribution of power from centralized, large-scale systems toward hyperlocal, repair-oriented, and reuse-based practices that position people as producers and maintainers within local material economies. By inhabiting these compromised, material \textit{``tangents''} (CI-8), scholars could enact a prefigurative post-growth that does not wait for a future transformation but begins with the immediate, messy realities of the present. CI-8 articulated:
\begin{quote}
    \textit{``We need to be prefigurative to already enact the values of post-growth research in the here and now, instead of waiting for some big transformation or revolution. But we also need to be honest about the tangents we are in, and maybe explain those tangents better.''}
\end{quote}

\begin{tcolorbox}
Deceleration and restraint are enacted at the scale of individual practice, but the material line of flight is bounded by what the assemblage will absorb. A researcher who publishes less provides fewer opportunities for colleagues to cite, fewer models for students, and a thinner record for evaluators. The molecular act of restraint is legible to molar metrics only as absence. What feels like refusal from the inside registers as underperformance from the outside.
\end{tcolorbox}

\subsubsection{Memory, Accountability, and Metric Subversion as Epistemic Line of Flight}
The final line of flight acted on the epistemic scale, challenging the molar privileging of novelty that fuels the growth assemblage. Co-inquirers advocated for a deterritorialization of the new, shifting HCI's orientation toward maintenance, continuity, and reuse. This represents a move to value \textit{``listening and deep reflection''} (CI-1) as scholarly virtues. It extended to practices of knowledge production, with co-inquirers critiquing the re-studying of structurally similar problems, e.g., bias, fairness, accountability, each time under a new technical guise, now AI, without adequately building on prior insights. For example, CI-9 argued:
\begin{quote}
    \textit{``How might we reuse knowledge in HCI? Every few years, we keep going down the same path\dots We had this whole thing with AI\dots Then we realized, `oh, we need explainable AI' and that was the solution. But then it had its limits. Then the conversation shifted to LLMs, and again, we have some interventions, and then we see there are limits. So, no matter what the particular shape of AI is like, we always keep rehashing, `Oh, there are like issues of fairness and bias.' That is not novel anymore\dots we just keep studying a more updated version with the same kind of problem structure.''}
\end{quote}
Co-inquirers emphasized resisting this churn by consolidating and deepening existing knowledge rather than repeatedly rediscovering known limitations. To them, however, resisting epistemic churn also meant reconsidering which kinds of knowledge deserve sustained attention. They described shifting writing practices by creating greater space for concerns previously relegated to the margins, such as relationships, care, context, and vulnerability, positioning them as central contributions to knowledge production instead of peripheral reflections. They also called for the subversion of dominant evaluation metrics. According to them, the dominant criteria of efficiency, usability, and optimization are fundamentally molar tools that cannot register post-growth values of sustainability and justice, demanding broader socio-ecological and spatio-temporal effects. As CI-3 argued, the current metrics are built for the single user and are ill-equipped for such effects, pointing out:
\begin{quote}
    \textit{``The systems that we are working on and using today are built on perfecting the user experience. It is built for efficiency for the single user of an application system. But post-growth\dots are not a `feature' that is associated with usability or efficiency of use or user experience.''}
\end{quote}
Altering evaluation metrics then requires a shift toward support over extraction, reframing impact as relational and redistributive rather than accumulative. %It demands a ``critical consciousness''~\cite{freire2020pedagogy} about the unmarked defaults of technological advancement. 
Co-inquirers called for a systematic accounting of the political and ecological costs of digital infrastructure, including those currently externalized by growth logics. CI-13 emphasized the need to model these consequences, arguing: 
\begin{quote}
    \textit{``It is very important that we become increasingly conscious about what we ultimately hope our systems will deliver in a political, economic sense\dots What is the cost of AI? What is the cost of cloud computing? What is the cost of having the Internet? How can we model the economic consequences of having it and not having it? We just had it and it was never really accounted for.''}
\end{quote}
%CI-13 framed this orientation as part of academia's role as a balancing force to industry---an independent position capable of foregrounding the concerns that market logics marginalize. 
By redirecting research agendas toward what growth logics systematically overlook, scholars enact an epistemic post-growth that privileges accountability and long-term consequence over novelty.

\begin{tcolorbox}
Resisting epistemic churn requires that synthesizing, maintenance-oriented scholarship be recognized as a contribution rather than a gap in productivity. But the metrics that govern recognition (e.g., citation counts) are the mechanisms through which churn is reproduced. The epistemic line of flight asks the assemblage to value what the assemblage is organized to overlook. 
\end{tcolorbox}

Through these temporal, relational, material, and epistemic movements, post-growth emerges as a molecular becoming that loosens the molar grip of the growth assemblage within the HCI academic plateau. But these movements do not unfold on neutral ground. The conditions that enable post-growth  become the mechanisms through which it is recaptured, which we examine next.

\subsection{What Pulls Back?}
%We noted that the lines of flight were captured from within their own enabling conditions. Each stratum below names the conditions of possibility turned into a mechanism of capture.

%The Rhizome Notes form a pattern in which each line of flight is captured by the logic internal to its own conditions of possibility. The strata we examine below are not separate obstacles that post-growth encounters after escaping growth's grip. They are the escape routes folding back on themselves. %This is what makes the growth assemblage self-renewing rather than merely persistent: it does not need to suppress alternatives from outside; it only needs to ensure that the conditions enabling alternatives are the same conditions that ultimately contain them.

The Rhizome Notes form a pattern. They show that each line of flight is captured by the logic internal to its own conditions of possibility. The strata we examine next are the escape routes folding back on themselves. Each stratum names the conditions of possibility turned into a mechanism of growth capture.
% We analyze these reterritorializing dynamics where the fluid, molecular movements of post-growth are captured, hardened into recognizable and manageable forms, and often rendered compatible with the growth assemblage. Rather than opposing any single line of flight, these dynamics cut across them, redirecting, constraining, or exhausting post-growth possibilities. 

\subsubsection{Temporal Stratum}\label{temporalstrata}
A primary site of stratification emerged through the tensions between crisis-driven urgency and post-growth engagement. According to the co-inquirers, the ecological and social crises generate temporal pressures that can inadvertently reterritorialize post-growth practice by accelerating the urgency that motivates it into growth-compatible timelines. Where post-growth requires slowness, care, and long-term engagement, crisis demands rapid, scalable intervention; and that demand, when internalized, collapses the temporal conditions that molecular becoming requires. CI-8 articulated this struggle, narrating:
\begin{quote}
    \textit{``We live in this urgentness} [sic: urgency] \textit{of multiple crises, and some things have to happen soon. But we also have to step back from this urgentness, take time, and embrace care for the people we work with, understanding them, supporting their negotiations, and doing ethnographic work in fields with controversial values and questions of great importance. Our work often takes years, because we don't yet fully understand what the problem is or how, as a community, it can be addressed.''}
\end{quote}
Co-inquirers cautioned that these crisis-driven timelines often foster a reterritorialization of top-down idealism, where the demand for speed collapses deliberation and privileges action over deep, situated understanding. Such pressures effectively reassert the growth logic of quick results and measurable output. However, co-inquirers refused to frame slowness as disengagement. They argued that it was a different temporal scale, as a generational becoming that sits uneasily with both crisis-urgency and the accelerated rhythms of academic production. CI-1 reflected, \textit{``This is how we have come this far. It doesn't take a day or a year. It's the labor of many years of shaping conversations, shaping narratives, and now it's for you to take on and carry forward, whatever futures you envision.''} Then the challenge, co-inquirers emphasized, is acting without rushing and resisting the molar pressure to convert molecular complexity into simplified, growth-compatible solutions. %Temporal lines of flight are reterritorialized when this slowness is collapsed into the acceleration that growth demands.

\subsubsection{Conceptual Stratum}

The conceptual openness that makes post-growth generative also makes it vulnerable; however, the mechanism of capture here is subtler than ambiguity. Co-inquirers described post-growth as \textit{``provocation''} (CI-1), \textit{``critique''} (CI-9), \textit{``vocabulary''} (CI-7), \textit{``tool''} (CI-4), \textit{``political stance''} (CI-6), and \textit{``economic alternative''} (CI-9). This plurality reflected the concept's cross-domain reach. But when a concept can mean \textit{``everything alternative''} (CI-11), it risks naming nothing that can be acted upon, and scholars faced with that openness may revert to familiar, growth-aligned patterns. CI-9 captured this stasis, positing:
\begin{quote}
    \textit{``It is not immediately clear how and where} [post-growth] \textit{fits. Should you try to shoehorn it in, or should you actively design research problems and inquiries around post-growth? That would be a good place to get some input from the community, and more experienced researchers\dots''}
\end{quote}
And the disciplinary gap compounded this. Post-growth draws heavily on economic and political critique, but HCI scholars are rarely trained to navigate them. As CI-2 noted, \textit{``It's not inherently in a design process to think economics.''} Without that grounding, systemic economic critiques tend to collapse back into individual-scale design interventions---a reterritorialization of the user-centered default that leaves growth's structural conditions intact.

%The most revealing form of conceptual capture, however, came from within post-growth commitment itself. CI-3, a senior designer explicitly sympathetic to post-growth, articulated a position of \textit{``growth agnosticism''} which was a deliberate hedging that reveals how the concept's political stakes can trigger a protective retreat even among allies. The concern was that a rigid post-growth paradigm risks becoming its own form of capture; in other words, an orthodoxy that forecloses the nuance growth's actual entanglements require. CI-13 gave this concern specific content, warning that post-growth could be reterritorialized into a form of austerity that undermines \textit{``hard-won social gains,''}  in domains, such as healthcare, education, and public infrastructure, where continued investment may remain necessary.

%This is conceptual capture at its most insidious, operating through the reasonable caution of researchers who understand post-growth well enough to fear what it might become. The result is a pull back toward moderation because the alternative feels politically risky to fully inhabit. Where the temporal stratum captures post-growth through urgency, the conceptual stratum captures it through the concept's internal logic that the more seriously a researcher takes post-growth's implications, the more exposed they become to the charge that it goes too far.

\vish{Not all conceptual tensions are forms of capture. Some co-inquirers questioned post-growth's assumptions and implications rather than the institutional difficulties of pursuing it. CI-3, a senior scholar sympathetic to post-growth, articulated a position of \textit{``growth agnosticism,''} questioning whether a rigid commitment to post-growth might become an orthodoxy that forecloses the nuances of growth's actual entanglements. CI-13 raised a related concern that post-growth could become a form of austerity, undermining \textit{``hard-won social gains''} in healthcare, education, and public infrastructure, where continued investment may remain necessary. These reservations reflect substantive questions about the political and economic implications of post-growth, particularly the relationship between ecological limits and social welfare. Such disagreements over post-growth's implications open possibilities for refining its commitments. Conceptual capture, however, may become a concern when such disagreements are resolved by returning to familiar disciplinary assumptions without engaging with the structural questions post-growth raises.}

\subsubsection{Aspirational Stratum}\label{aspirationalstrata}
The most pervasive form of stratification emerged through the friction between a scholar's molecular commitment to post-growth and the molar requirements of professional survival. %In this, post-growth is managed as a professional risk.
Here, the desire to build a scholarly career becomes the mechanism through which capture operates. %Co-inquirers described career precarity as a reterritorializing force that operated through job markets and evaluation systems to filter which research trajectories were permissible.

A primary site of capture was the labeling of post-growth as too radical or too political. Co-inquirers noted that alternative orientations were often delegitimized by being cast as \textit{``activism''} rather than \textit{``rigorous scholarship,''} (CI-2). CI-2 described this reterritorializing dismissal in faculty and student contexts, asserting, \textit{``I have colleagues who think post-growth is political left wing, and why should we teach this to students. Some students are also questioning why this is valuable because this is not what the industry asked for.''} Such a framing recasts critical engagements with the political economy as inappropriate for technical inquiry, effectively stratifying the field into neutral (growth-oriented) and partisan (post-growth) research. These framings unevenly distribute professional legitimacy, making the professional risks of pursuing post-growth differ across institutional positions. 

The dynamics played out differently across disciplinary contexts. According to co-inquirers, students in technical HCI programs often approached post-growth perspectives cautiously, viewing them as professionally risky or irrelevant, while those in design-oriented settings were more receptive. However, the dynamics were most acutely felt as an uneven distribution of capacity across career stages. For early-career researchers, the pressure to remain \textit{``visible''} and \textit{``legitimate''} (CI-5) within the growth assemblage necessitated a molecular moderation of their critical commitments. CI-5 articulated the \textit{``luxury''} of resistance currently out of reach, sharing:
\begin{quote}
    \textit{`` If I do otherwise,} [follow post-growth commitments] \textit{I will not be visible enough by the time I go to job market\dots I feel most people who resist are probably in a position where tenured\dots I cannot have the luxury to do that resistance at this point.''}  
\end{quote}

Many framed the structural contradiction in which early-career researchers were encouraged to develop critical commitments, yet lacked the authority to act on them within existing systems. CI-1 said, \textit{``We are early career. We do not have the power or agency to run those systems or to decide for ourselves. Surely we would reach there, but it takes negotiations, balances, and contradictions.''} CI-6 echoed this, noting \textit{``As a junior researcher, I have to abide by the existing success criteria to be successful and to have a voice in this area of work.''} This created a structural contradiction where the work of questioning growth was routinely deferred to an imagined future---\textit{after graduation} or \textit{after tenure} or perhaps never. %This deferral represents a capture of the future. The molar conditions that promise future autonomy (e.g., tenure) simultaneously prune and shape the researcher in the present, potentially foreclosing the very radical futures they hope to eventually cultivate. 

\section{DISCUSSION}
The findings reveal a field caught in a recursive trap; the conditions that make post-growth necessary may make it difficult to pursue without being reshaped by the logics it seeks to contest. We now turn to \textit{what this trap looks like as a system and how to disrupt it}. 

We theorize growth capture as a self-renewing cycle operating in HCI. \vish{Then drawing on other critical transformations in HCI, we examine how collective practices can persist through capture and rework the conditions through which growth reproduces itself}. We offer a diagnostic tool that allows scholars to locate themselves within the cycle and identify where they can intervene, individually and collectively. \textit{The cycle names the system, the rhythm shows it can be moved, and the map names where to push.} %\sharma{These dimensions are informed by the growth entanglements we traced across co-inquirers' accounts, and we extend them to theorize how such entanglements may become self-renewing, particularly as researchers carry learned institutional expectations into subsequent roles and practices.}

\subsection{The Capture}\label{cycle}
\sharma{Reading our co-inquirers' accounts together, we conceptualize growth capture as a recursive cycle operating across four interconnected dimensions.} What counts as a legitimate response shapes what is considered worth pursuing. What is worth pursuing determines what gets resourced, published, and cited, which narrows what can be known. What can be known shapes who scholars learn they are permitted to become, which commitments are survivable, and which must be moderated or deferred. The scholars produced through these conditions may then reproduce the criteria that determine what counts as legitimate research for subsequent generations. The cycle becomes a trap because operating outside these arrangements remains more costly than operating within them, although its reproduction is not inevitable or entirely closed. 

We now examine how these dimensions operate together, \sharma{bringing our findings into conversation with HCI scholarship. Although we present the dimensions as analytically distinguished, they remain entangled in practice; the cycle traces their mutually reinforcing relationships instead of a fixed sequence through which every scholarly trajectory passes. }

\subsubsection{Capturing Ontology}
Growth has been normalized in HCI, so embedded in its thought and practice that it often recedes from view~\cite{wolf2022designing,sharma2025post,sharma2024post}. Growth imperatives can be seen in the uncontested scaling of technologies, the optimization of algorithms, and the pursuit of efficiency down to the very lines of code~\cite{sharma2025reflection,nardi_computing_2018,borning_invisiblemateriality_2020}. Our findings make visible that this normalization operates in academic HCI practice. Co-inquirers described technological intervention as an implicit expectation for legitimate HCI contributions, even when the problems being studied were fundamentally structural. In their institutional settings, scalability became a criterion for recognizing research as valuable, rendering situated, small-scale, or non-technological responses less legitimate. 

\textit{These accounts suggest that growth operates beyond an ideology or value, shaping the very assumptions about what constitutes a legitimate research problem and response.} Growth does not require researchers to explicitly subscribe to its principles; it is reproduced through the disciplinary expectations that determine which questions are worth asking, which responses are recognized as contributions, and which alternatives remain difficult to pursue. In this sense, growth functions as an ontological assemblage that establishes the conditions through which particular forms of value, knowledge, and scholarly identity become possible. Our findings reveal that these assumptions are sustained through pressures to remain visible, employable, and credible within the field. Research that questions technological intervention, resists scale, or prioritizes maintenance, care, and continuity must negotiate institutional expectations that privilege novelty and expansion. The molar logic of ``move fast and break things''~\cite{vardi2018move} is celebrated, while molecular efforts to ``move slowly and maintain things'' struggle for legitimacy. 

This ontological capture establishes the terms through which research is subsequently judged worth doing at all.

\subsubsection{Capturing Axiology}
Once particular responses become recognized as legitimate, evaluation practices determine which of them become professionally valuable. \sharma{We noted this valuation operating through funding decisions, publication expectations, and institutional evaluation. Co-inquirers described that funding regimes privilege research aligned with market imperatives and national competitiveness, making alternative orientations, such as more-than-human design, difficult to justify and resource. They discussed that securing publications, grants, and professional recognition often required fitting research into narrow institutional narratives, while intensifying expectations for publication output, particularly during doctoral training, left little room for slower and more deliberate inquiry.} These accounts reveal that research oriented toward technological innovation, scalability, and visible outputs becomes easier to support, while alternatives struggle to acquire value.

Such valuation practices prioritize growth logics of novelty, speed, and accumulation, producing quantifiable indicators that serve as ``asignifying''\footnote{Systems that do not function through meaning, representation, or language, but through material, quantitative, and machinic processes~\cite{genosko2008signifying}. Asignifying emphasizes that growth-oriented metrics (e.g., citation counts) do not care about the quality or meaning of the research but about the numerical flow and speed of the system.}~\cite{genosko2008signifying} proxies for research quality. These metrics, amplified by funding agencies and big tech, eventually harden into a ``common sense''~\cite{foucault1997masked} that dictates the criteria by which future work is assessed. \textit{Through this cycle, growth becomes the means of production and the metric of judgment, capturing academic value and reterritorializing it as a predominantly accumulative venture. }

\sharma{Our co-inquirers' calls for decelerating publication rhythms and recognizing the often-invisible labor of sustaining community relationships expose what these systems of valuation leave unrecognized.} When novelty and productivity become dominant measures of scholarly worth, the labor of sustaining, maintaining, and repairing existing systems is marginalized and made illegible~\cite{sharma2023post,sramek2025research,sharma2025sustainability,russell2018after,jackson201411,thomas2024historical}. Consequently, the field rewards the production of the ``new,'' while the relational labor required to maintain long-term community partnerships, steward ongoing engagements, or responsibly sunset harmful technologies remains professionally unrewarded and ``clashes with the rhythms of ACM publication venues''~\cite{thomas2024historical}. 

\vish{Axiological capture does more than determine which research receives recognition and resources; it shapes which forms of knowledge can be pursued, sustained, and carried forward.
}

\subsubsection{Capturing Epistemology}
The cumulative consequence of these systems of valuation is an \textit{epistemic narrowing} of what HCI produces, remembers, and builds upon. \sharma{Our findings highlight that the pressures to pursue novelty, demonstrate impact, and remain relevant to emerging technological trends shape the directions of knowledge production. Co-inquirers described the growing ``LLM-ification'' of HCI, where research attention, resources, and institutional priorities become concentrated around AI, often at the expense of the field's interdisciplinary commitments. They questioned the long-standing concerns regarding bias, fairness, and accountability being repeatedly reframed as novel ``AI problems,'' bypassing decades of substantive scholarship.} \textit{These accounts reveal a process of \textit{epistemic churn}, where familiar structural problems are continually ``rediscovered'' under fashionable technological guises}~\cite{sharma2025challenging,chen2025sharply}. Instead of building cumulative understanding, the field risks reproducing familiar questions through successive technological cycles, while the knowledge needed to address their underlying conditions remains fragmented or overlooked.

The epistemic churn reflects broader concerns about the stratification of academic labor and research ``junkification''~\cite{sramek2025research,rhodes2025junkification,berg2025slow}. Scholarly quality is eroded by a commodification process that substitutes deep understanding for numerical proxies such as impact factors, citation counts, and grant totals that stand in for intellectual worth~\cite{rhodes2025junkification}. \sharma{Our co-inquirers' accounts of intensifying publication expectations and the difficulty of sustaining slower, relational forms of inquiry reveal that these pressures operate within HCI academic practice.} The environment produces a ``defensive, reactive, and limited'' scholarship~\cite{thomas2024historical}, where the pressure to signal worth through volume eclipses the slow, molecular accumulation of institutional memory and long-term community engagement~\cite{pardo2022quantified,owens2021innovation}. HCI academics are pressured to publish early and often, which runs counter to deep thinking and deliberate action---the ``true essence''~\cite{sharma2023post} of academia. Such pressures can encourage ``quick'' methodologies designed to produce disposable artifacts for the next publication cycle~\cite{thomas2024historical,sanchez2025let}, alongside the pursuit of often short-lived ``hot topics''~\cite{sramek2025research,sanchez2025let,parvin2020unintended,LLMWrapp16:online}.% critiques, ``LLM wrapper'' papers can engage structural problems only at a surface level, presenting prompt engineering as a substitute for deeper disciplinary engagement.

\vish{Our findings also suggest that epistemological capture operates by shaping what the field is able to retain and recognize as worth knowing. The molar logic of technological novelty can displace cumulative understanding, producing a form of \textit{epistemic amnesia}.} \citet{chen2025sharply} identify this amnesia in HCI, noting the erosion of the field's historical strengths, including its capacity to produce ``out-of-the-box or even paradigm-shifting'' insights. The recursive consequence is that research valued for its novelty shapes subsequent knowledge production, while previously established insights risk becoming invisible or must be repackaged to regain legitimacy. 

These epistemic conditions shape the kinds of researchers and scholarly commitments that remain professionally viable

\subsubsection{Capturing Subjectivation}
Our findings reveal a series of reterritorializing strata---temporal, conceptual, and aspirational---through which attempts to post-growth are recaptured by the molar logics the researchers seek to contest. \sharma{Across these tensions, co-inquirers described that their commitments to post-growth were negotiated, moderated, or deferred in response to the conditions of academic practice.} \textit{Capture then operates upon researchers themselves, shaping the kinds of scholarly identities and commitments that become professionally survivable within HCI.}

We noted that the temporal stratum emerged as the molar urgency of global crises collides with the molecular slowness required for careful research. Here, the impulse to do something \textit{now} often reinscribes the very solutionism post-growth seeks to unsettle---a paradox where crisis becomes an alibi for acceleration and not an invitation to pause. \vish{Conceptual tensions similarly emerged as co-inquirers negotiated the intellectual demands of engaging with post-growth. They described uncertainties around the meaning and scope of post-growth, alongside concerns about their disciplinary preparation to engage with economic and political questions. Such uncertainties could encourage the moderation of critical positions or their translation into more familiar, institutionally legible research orientations.} Most insidiously, the aspirational stratum functioned as a capture of subjectivity, particularly for early-career researchers. The pressure to remain legible and competitive within the growth-oriented job market forces a molecular moderation of one's values. As co-inquirers shared, post-growth commitments were often deferred to an imagined future of stability---\textit{after} graduation or tenure. This deferral underscores that recapture operates through the structuring conditions of academic labor. Researchers learn to navigate precarity by internalizing growth logics so thoroughly that alternative orientations become increasingly risky. 

The conditions of academic aspirations delimit the boundaries of what scholarship is imaginable. A researcher who learned which commitments are survivable \vish{may go} on to frame the next research question, write the next grant, evaluate the next paper, and teach the next student---reproducing the ontological default. \sharma{Then, the institutional conditions that shape scholarly subjectivities may be carried forward through the practices of those who learn to navigate them. At the same time, scholars participate in their ongoing reconfiguration of these structures. The commitments they carry forward, including those cultivated through collective resistance, as our findings highlight, may introduce differences into the very practices through which the next generation of researchers is shaped.}

Across the cycle, growth's capture of HCI is a system of institutional reproduction. \sharma{However, it does not exhaust the possibilities. The molecular movements identified in our findings may interrupt or partially reconfigure the conditions of the cycle. We turn to these movements next.}

\subsection{The Becoming}
%Alongside the self-reinforcing cycle, a rhythm persists,. 
The co-inquirers' accounts, read alongside HCI's own history, suggest that molecular practices may gain institutional footholds generating new lines of flight from within. What persists through these negotiations may alter the conditions under which subsequent movements emerge. %Post-growth HCI, in this sense, is a becoming---an ongoing process of experimentation, stabilization, and reconfiguration under conditions of growth's capture.

\subsubsection{Institutional Stabilization}
Paradigm-challenging orientations rarely enter a field without resistance~\cite{kuhn1970structure}. But as the history of HCI demonstrates, such friction does not foreclose change. The field has repeatedly shown a capacity to be reshaped by ideas initially dismissed as peripheral, political, or insufficiently technical~\cite{bodker2015third,frauenberger2019entanglement}. Orientations such as Feminist HCI~\cite{bardzell_feminist_2010}, Queer HCI~\cite{o2025finding}, Sustainable HCI~\cite{blevis_sustainable_2007,nathan2012sustainable}, and Decolonial HCI~\cite{alvarado2021decolonial} all entered under conditions of skepticism and even rejection~\cite{bodker2006second,thomas2024historical}. These molecular lines of flight challenged the field's unmarked defaults while developing, through sustained scholarship and community-building, more durable assemblages of practice. \textit{Their institutional recognition opened additional possibilities for questioning what HCI could legitimately attend to.}% In doing so, they expanded what HCI could legitimately attend to, encompassing questions of normativity and identity, ecological relations, material limits, and colonial power. 

When Shaowen Bardzell~\cite{bardzell_feminist_2010} formalized feminist commitments that already circulated in HCI practice, the intervention succeeded because of specific institutional work that preceded and accompanied it. The work included a critical mass of scholars publishing in HCI venues who could cite and extend one another, a vocabulary sufficient to travel across subfields without dissolving into generality, and a framing that connected feminist critique to HCI's existing commitments to the user rather than positioning it as an external political imposition~\cite{kumar2019engaging,bardzell2010lens,de2024guidelines,fiesler2016archive,chivukula2020bardzell}. \vish{The line of feminist flight cohered into an assemblage because it found institutional footholds. Then, recognition made feminist commitments more durable. }The trajectory of Feminist HCI reveals that critical orientations require deliberate cultivation, sustained over years, through the work of reviewing, citing, organizing, and refusing to let such orientations be absorbed as design features rather than as structural critiques---and it continues reshaping the field~\cite{campo2026chi,zhang2026legitimizing,zhao2026filtering,zhang2026onycho}.

Post-growth is encountering similar transitions~\cite{sharma2025post}. Its vocabulary is developing through ongoing scholarly exchanges, while dedicated venues~\cite{wu2025alternative,sharma2026cultivating,kuijer2026post}, recognized contribution types~\cite{sharma2025challenging,sharma2025reflection,hayes2020inclusive,nilsson2024we,yoo2025translating}, and hiring practices that reward post-growth commitments, are only beginning to emerge. The current state of post-growth resembles the pre-consolidated moments of other critical orientations~\cite{sharma2025post}. As feminist commitments circulated within HCI long before their formal articulation by Bardzell~\cite{bardzell_feminist_2010}, \vish{post-growth sensibilities are present across dispersed practices, some of which may become more visible through collective articulation~\cite{nardi_computing_2018,nardi_design_2019,scuri2022hitting,tomlinson_suffering-centered_2020}, while others remain outside established disciplinary forms.} Naming post-growth, then, is a strategic act of making visible the lines of flight in motion in HCI.

\sharma{Institutional stabilization, however, does not eliminate the need for persistence; it changes the conditions under which critical commitments must continue to be negotiated and defended.}

\subsubsection{Resistance-via-Persistence}
The path toward Post-growth HCI has not been smooth~\cite{sharma2025post}. Early articulations encountered repeated rejection~\cite{sharma2025post,sharma2023post}. But its line of flight has survived because of the structural redistribution. The setbacks were not borne by individuals alone; they were navigated collectively through like-minded scholars~\cite{sharma2024post,sharma2025advancing,sharma2026cultivating,kuijer2026post}, through collaborations that distributed the labor of persistence~\cite{sharma2024nurturing,kuijer2024designing,10.1145/3757279.3788811}, and through collective efforts to refine arguments in response to critique~\cite{sharma2025reflection,sharma2025challenging,sharma2025sustainability,wu2025alternative}. This trajectory echoes what prior paradigm-shifting work in HCI has shown us~\cite{bardzell_feminist_2010,alvarado2021decolonial,forlano2017posthumanism} that resistance need not be understood as obstruction; \textit{resistance can be productive}. Repeated articulation, careful engagement with critique, and the patient work of building communities can allow alternatives to flourish~\cite{sharma2025reflection}.  

Cultivating post-growth requires understanding \textit{persistence as an infrastructure}. It requires continuously problematizing growth whose effects extend across HCI's ontology, axiology, epistemology, and subjectivation. In this respect, the growing \textit{Post-growth HCI Collective}\footnote{Click: \href{https://pghci.notion.site/collective}{\textit{Post-growth HCI Collective}}} serves as an exemplar of this collective assemblage of enunciation. It represents a site of molecular resistance---a \textit{deliberate} refusal to let one's values be swept away by the molar tide of the ``next big thing.'' By building a shared vocabulary and a sheltering milieu, such collectives create conditions through which alternative orientations can persist, develop connections, and contest the arrangements that threaten to absorb them. Their significance lies in sustaining spaces from which dominant assumptions can continue to be questioned, including when post-growth itself gains institutional recognition. This is active stewardship, ensuring that even as the growth assemblage attempts to capture the field, the lines of flight remain open, persistent, and increasingly difficult to ignore. These infrastructures are beginning to take shape, as evident in pedagogical experiments~\cite{eriksson2022addressing,grande2022role,karusala_care_2017,jackson2014breakdown,sharma2026cultivating,sharma2026beyond}, collective organizing~\cite{sharma2024post,sharma2025advancing,wu2025alternative,sharma2026cultivating,kuijer2026post}, and alternative venues~\cite{song2024sustainable,sabie2022unmaking}. Persistence \textit{is} resistance.

\begin{figure*}[!ht]
\caption{\textbf{A diagnostic map for questioning growth and practicing Post-growth HCI.}}
\label{fig:diagnostic-guide-1}

\small
\setlength{\tabcolsep}{6pt}
\renewcommand{\arraystretch}{1.28}

\begin{tcolorbox}[
    enhanced,
    colback=white,
    colframe=pgline,
    boxrule=0.5pt,
    arc=1.5mm,
    left=2mm,
    right=2mm,
    top=1.5mm,
    bottom=1.5mm
]
\vspace{1em}
% ---------------------------------------------------------
\begin{tcolorbox}[
    colback=pggray,colframe=pgline,boxrule=0.4pt,arc=1mm,
    left=1.5mm,right=1.5mm,top=1mm,bottom=1mm]
\centering\textsc{Problem Framing \& Epistemic Scope}
\end{tcolorbox}

\begin{tabularx}{\textwidth}{>{\raggedright\arraybackslash}X >{\raggedright\arraybackslash}X >{\raggedright\arraybackslash}X}
{Growth Entanglement} & {Lines of Flight} & {Reterritorialization Risks} \\

Defaulting to technological intervention; framing structural problems as design problems; ``peppering'' research with technology to secure legitimacy
&
Questioning whether a problem is technological at all; centering maintenance, care, or refusal as primary contributions
&
Critiques of techno-solutionism reabsorbed as ``human-centered'' wrappers that retain logics of scale and novelty
\end{tabularx}

\begin{tcolorbox}[
    colback=white,colframe=pgline,boxrule=0.35pt,arc=0.8mm,
    left=1.2mm,right=1.2mm,top=0.8mm,bottom=0.8mm]
{Reflective questions}\newline
\textit{What would my research look like if producing a technology were not the primary goal?}\newline \textit{What structural conditions am I treating as given?}
\end{tcolorbox}

% ---------------------------------------------------------
\begin{tcolorbox}[
    colback=pggray,colframe=pgline,boxrule=0.4pt,arc=1mm,
    left=1.5mm,right=1.5mm,top=1mm,bottom=1mm]
\centering\textsc{Evaluation \& Metrics}
\end{tcolorbox}

\begin{tabularx}{\textwidth}{>{\raggedright\arraybackslash}X >{\raggedright\arraybackslash}X >{\raggedright\arraybackslash}X}
{Growth Entanglement} & {Lines of Flight} & {Reterritorialization Risks} \\
Publishing to volume; treating novelty as the primary signal of quality; optimizing for citation impact; equating scale of deployment with legitimacy of contribution
&
Decelerating publication rhythms; centering relational and maintenance labor; proposing alternative contribution types
&
Alternative metrics reintegrated as ``broader impacts'' within evaluation frameworks that still prioritize accumulation
\end{tabularx}

\begin{tcolorbox}[
    colback=white,colframe=pgline,boxrule=0.35pt,arc=0.8mm,
    left=1.2mm,right=1.2mm,top=0.8mm,bottom=0.8mm]
{Reflective questions}\newline
\textit{Are we evaluating contributions, or tracking the pace of technological change?}\newline \textit{What forms of labor (e.g., maintenance, refusal, care) become unintelligible when accumulation is the dominant measure of worth?}\newline \textit{What would it mean to publish less but with care?}
\end{tcolorbox}

% ---------------------------------------------------------
\begin{tcolorbox}[
    colback=pggray,colframe=pgline,boxrule=0.4pt,arc=1mm,
    left=1.5mm,right=1.5mm,top=1mm,bottom=1mm]
\centering\textsc{Funding \& Institutional Positioning}
\end{tcolorbox}

\begin{tabularx}{\textwidth}{>{\raggedright\arraybackslash}X >{\raggedright\arraybackslash}X >{\raggedright\arraybackslash}X}
{Growth Entanglement} & {Lines of Flight} & {Reterritorialization Risks} \\
Framing research around ``national interest'' or industry relevance to secure funding; sidelining critical questions that cannot be made legible to market logics
&
Pursuing small grants and institutional fellowships that create protected time; building interdisciplinary alliances across and beyond computing
&
Funding secured for critical work reorients toward deliverables and timelines that reassert growth rhythms
\end{tabularx}

\begin{tcolorbox}[
    colback=white,colframe=pgline,boxrule=0.35pt,arc=0.8mm,
    left=1.2mm,right=1.2mm,top=0.8mm,bottom=0.8mm]
{Reflective questions}\newline
\textit{What research questions have I abandoned or deferred because they seemed unfundable?}\newline \textit{Who decides what counts as impactful in my work?}
\end{tcolorbox}

% ---------------------------------------------------------
\begin{tcolorbox}[
    colback=pggray,colframe=pgline,boxrule=0.4pt,arc=1mm,
    left=1.5mm,right=1.5mm,top=1mm,bottom=1mm]
\centering\textsc{Collaboration \& Community}
\end{tcolorbox}

\begin{tabularx}{\textwidth}{>{\raggedright\arraybackslash}X >{\raggedright\arraybackslash}X >{\raggedright\arraybackslash}X}
{Growth Entanglement} & {Lines of Flight} & {Reterritorialization Risks} \\
Working in isolation; absorbing professional risk individually; building networks instrumentally rather than as sites of shared legitimation
&
Participating in collectives that distribute risk and develop shared vocabularies; treating community-building as scholarly labor
&
Collectives become institutionalized only as workshops or SIGs that require productivity outputs to justify their existence
\end{tabularx}

\begin{tcolorbox}[
    colback=white,colframe=pgline,boxrule=0.35pt,arc=0.8mm,
    left=1.2mm,right=1.2mm,top=0.8mm,bottom=0.8mm]
{Reflective questions}\newline
\textit{Where do I find intellectual and emotional sustenance for this work?}\newline \textit{Who holds me accountable to my post-growth commitments?}\newline \textit{How can I contribute to the community?}\newline \textit{What institutional conditions are our collective practices beginning to change, and which remain intact?}
\end{tcolorbox}
\vspace{1em}
\end{tcolorbox}

\Description{Part I of a diagnostic guide for practicing Post-growth HCI. It includes four sites of HCI academic practice: problem framing and epistemic scope; evaluation and metrics; funding and institutional positioning; and collaboration and community. Each site includes growth entanglements, lines of flight, reterritorialization risks, and reflective questions.}
\end{figure*}

\begin{figure*}[!t]
%\caption{\textbf{A diagnostic guide for practicing Post-growth HCI (Part II).}}
\label{fig:diagnostic-guide-2}

\small
\setlength{\tabcolsep}{6pt}
\renewcommand{\arraystretch}{1.28}

\begin{tcolorbox}[
    enhanced,
    colback=white,
    colframe=pgline,
    boxrule=0.5pt,
    arc=1.5mm,
    left=2mm,
    right=2mm,
    top=1.5mm,
    bottom=1.5mm
]
\vspace{1em}
% ---------------------------------------------------------
\begin{tcolorbox}[
    colback=pggray,colframe=pgline,boxrule=0.4pt,arc=1mm,
    left=1.5mm,right=1.5mm,top=1mm,bottom=1mm]
\centering\textsc{Pedagogy \& Knowledge Transmission}
\end{tcolorbox}

\begin{tabularx}{\textwidth}{>{\raggedright\arraybackslash}X >{\raggedright\arraybackslash}X >{\raggedright\arraybackslash}X}
{Growth Entanglement} & {Lines of Flight} & {Reterritorialization Risks} \\
Teaching only growth-compatible skills; omitting political economy from HCI curricula; treating sustainability as a design feature instead of a structural question
&
Seeding alternative imaginaries in coursework; modeling refusal and restraint; foregrounding care and ecological limits as epistemic starting points
&
Post-growth content reduced to a module or elective that leaves the core curriculum's growth assumptions intact
\end{tabularx}

\begin{tcolorbox}[
    colback=white,colframe=pgline,boxrule=0.35pt,arc=0.8mm,
    left=1.2mm,right=1.2mm,top=0.8mm,bottom=0.8mm]
{Reflective questions}\newline
\textit{What dispositions am I cultivating in students? Critical consciousness or competitive legibility?}\newline \textit{What am I not teaching because it might create a ``reality shock''?}
\end{tcolorbox}

% ---------------------------------------------------------
\begin{tcolorbox}[
    colback=pggray,colframe=pgline,boxrule=0.4pt,arc=1mm,
    left=1.5mm,right=1.5mm,top=1mm,bottom=1mm]
\centering\textsc{Methodological Choices}
\end{tcolorbox}

\begin{tabularx}{\textwidth}{>{\raggedright\arraybackslash}X >{\raggedright\arraybackslash}X >{\raggedright\arraybackslash}X}
{Growth Entanglement} & {Lines of Flight} & {Reterritorialization Risks} \\
Scaling participatory methods to reach larger samples; privileging generalizable findings over situated accounts; treating depth as a limitation
&
Refusing extractive research designs; decelerating fieldwork to honor relational labor; defending small-scale contributions on their own terms
&
Hyperlocal methods relabeled as ``pilot studies'' pending scale-up, reintroducing the scaling imperative at the methodological level
\end{tabularx}

\begin{tcolorbox}[
    colback=white,colframe=pgline,boxrule=0.35pt,arc=0.8mm,
    left=1.2mm,right=1.2mm,top=0.8mm,bottom=0.8mm]
{{Reflective questions}\newline
\textit{What would this method look like if ``scale'' were not a virtue?}\newline \textit{Am I treating depth as a shortcoming or a site of knowledge?}}
\end{tcolorbox}

% ---------------------------------------------------------
\begin{tcolorbox}[
    colback=pggray,colframe=pgline,boxrule=0.4pt,arc=1mm,
    left=1.5mm,right=1.5mm,top=1mm,bottom=1mm]
\centering\textsc{Career Navigation \& Temporal Horizons}
\end{tcolorbox}

\begin{tabularx}{\textwidth}{>{\raggedright\arraybackslash}X >{\raggedright\arraybackslash}X >{\raggedright\arraybackslash}X}
{Growth Entanglement} & {Lines of Flight} & {Reterritorialization Risks} \\
Deferring post-growth commitments to after graduation, after tenure, after stability; moderating critical public positions to remain ``visible'' and ``hireable''
&
Enacting prefigurative post-growth in the present through small, tractable practices; recognizing that deferral is itself a form of capture
&
Career milestones that were supposed to unlock post-growth practice instead introduce new constraints that justify further deferral
\end{tabularx}

\begin{tcolorbox}[
    colback=white,colframe=pgline,boxrule=0.35pt,arc=0.8mm,
    left=1.2mm,right=1.2mm,top=0.8mm,bottom=0.8mm]
{Reflective questions}\newline
\textit{What am I waiting for before practicing post-growth in earnest?}\newline \textit{What futures remain imaginable if patience, continuity, and stewardship are systematically outpaced by the next attractor?}
\end{tcolorbox}

% ---------------------------------------------------------
\begin{tcolorbox}[
    colback=pggray,colframe=pgline,boxrule=0.4pt,arc=1mm,
    left=1.5mm,right=1.5mm,top=1mm,bottom=1mm]
\centering\textsc{Knowledge Inheritance \& Citation Practices}
\end{tcolorbox}

\begin{tabularx}{\textwidth}{>{\raggedright\arraybackslash}X >{\raggedright\arraybackslash}X >{\raggedright\arraybackslash}X}
{Growth Entanglement} & {Lines of Flight} & {Reterritorialization Risks} \\
Following hype cycles; restudying known structural problems under new technical wrappers; treating prior scholarship as background rather than foundation
&
Building explicitly on existing post-growth and critical scholarship; naming the genealogy of ideas; resisting epistemic churn through synthesis and continuity
&
Deliberate, synthesizing scholarship rendered invisible by metrics that reward novelty; citation practices that reproduce the field's amnesia
\end{tabularx}

\begin{tcolorbox}[
    colback=white,colframe=pgline,boxrule=0.35pt,arc=0.8mm,
    left=1.2mm,right=1.2mm,top=0.8mm,bottom=0.8mm]
{Reflective questions}\newline
\textit{When changing the object of study counts as originality, what exactly is HCI claiming to know, remember, or build upon?}\newline \textit{What kind of field do we become when remembering, citing, and sustaining prior scholarship is treated as optional rather than foundational?}
\end{tcolorbox}
\vspace{1em}
\end{tcolorbox}

\Description{Part II of a diagnostic guide for practicing Post-growth HCI. It includes four sites of HCI academic practice: pedagogy and knowledge transmission; methodological choices; career navigation and temporal horizons; and knowledge inheritance and citation practices. Each site includes growth entanglements, lines of flight, reterritorialization risks, and reflective questions.}
\end{figure*}

\subsubsection{Reworking the Conditions of Capture}
\sharma{The recursive cycle does not foreclose transformation. The molecular movements identified in our findings could act upon the conditions through which growth reproduces itself.}

Co-inquirers described small, situated acts, such as foregrounding maintenance over innovation in coursework, refusing extractive research practices, and cultivating alternative sensibilities among students. These acts may not always register as immediate ``impact;'' however, they can carry alternative commitments into future academic and professional practices. At the same time, the aspirational pressures remind us that these commitments remain vulnerable when individuals must negotiate growth-oriented institutions on their own. Then, their persistence depends partly on the collective and institutional arrangements within which they are cultivated. Reading groups, workshops, and informal networks can provide a shared vocabulary through which otherwise dispersed post-growth commitments become recognizable. They redistribute some of the intellectual and professional risks of pursuing research that remains marginal to HCI's dominant priorities. Such collectives may interrupt the capture of scholarly subjectivity, where early-career researchers learn to moderate or defer their commitments to remain professionally legitimate. As these commitments are carried into practices of reviewing, mentoring, publishing, and organizing, they may begin to alter the criteria through which research gains legitimacy and value. \textit{The movement then does not end with collective persistence; it may work back upon the ontological and axiological conditions that shape subsequent scholarly trajectories.}

\sharma{However, recognition may bring the risk of reterritorialization. Collectives may become another source of publication demands, workshops may be valued primarily for their outputs, and alternative research orientations may be accommodated without altering the dominant criteria of academic success. To avoid this, our attempts could involve the stabilization of new arrangements, through which alternative practices acquire the institutional support needed to persist and reshape the conditions under which they operate. This possibility of \textit{strategic reterritorialization} requires engagement with organizational and systemic arrangements. It asks for, as co-inquirers noted, evaluating practices that recognize long-term community engagement, pedagogical labor, maintenance, and deliberate inquiry may create conditions under which post-growth commitments become professionally sustainable~\cite{sharma2025challenging,thomas2024historical}. Such changes would entail restructuring the criteria by which academic contributions are valued and scholarly careers are made possible. At a broader scale, it entails challenging the funding structures, publication regimes, and disciplinary boundaries through which growth continues to organize HCI. }

\sharma{These movements should not be treated as separate levels of intervention or a linear pathway from individual action to systemic transformation. They are interconnected sites through which the conditions of growth capture may be contested and partially reconfigured. Each opening remains vulnerable to capture, but each may also carry forward differences that alter what the next recurrence makes possible. Post-growth HCI, in this sense, is a \textit{becoming}---an ongoing process of experimentation, stabilization, and reconfiguration under conditions of growth's capture.}

\subsection{The Diagnosis}

To support strategic reterritorialization, we offer a diagnostic map in \autoref{fig:diagnostic-guide-1}. The map invites reflection on whether our practices accommodate existing growth arrangements or begin to rework the conditions through which growth reproduces itself. It is organized around sites of practice, reflecting our argument that growth operates as an assemblage, and thereby without a single entry point. Within each site, we invite scholars to notice where growth operates in their practice, recognize openings for lines of flight, and anticipate the conditions under which these openings may be recaptured. The accompanying reflective questions invite scholars to situate these movements within their contexts and experiences. 

These movements need not be read sequentially; scholars may enter through an entanglement they experience, an alternative they are already practicing, or a moment in which their commitments have been recaptured. For example, a doctoral researcher under career precarity may enter through Career Navigation and find relational lines of flight most immediately available. We also encourage reading across sites, tracing, for example, connections between funding expectations, methodological choices, and the forms of knowledge legitimized through evaluation practices. These multiple entry points afford collective capacities to intervene in the recursive cycle. A junior faculty member may recognize that publication pressures compel them to prioritize rapid contributions over sustained community engagement, but have limited authority to change these expectations. Bringing these experiences into conversations with senior colleagues or departmental committees could help connect their individual experiences to the institutional practices that sustain them. Faculty and department chairs might then reconsider hiring expectations or evaluation criteria, while conference organizers and reviewers could examine which forms of scholarly contribution their venues recognize and reward. Such coordinated efforts may begin to rework the conditions through which publication pressures are reproduced.

The map is not an exhaustive account of or a prescription for escaping growth's operations. We invite scholars to revisit, extend, and reconfigure it as they encounter other entanglements and possibilities in their practice.

\section{THE END OF A BEGINNING}
The complexity of HCI's engagement with growth demands that we resist offering straightforward ``solutions''---there are none. Our intention with this paper has been to \textit{admire the problem}, attending to the contradictions, tensions, and compromises through which growth is reproduced, including in our attempts to challenge it. 

The necessity of action does not diminish the necessity of understanding. Meaningful change requires sustained critical engagement with the conditions we seek to transform. It is crucial ``to ask better questions, and to help others ask better questions---instead of coming up with tired knee-jerk answers that have proved to be inadequate again and again'' \cite{eriksson2023exploring}.

By centering HCI academia, we have illuminated one plateau. Others, such as industry or non-profit, remain only partially visible, contending with different territorializing forces; for example, in industry, growth is mediated via molar logics of quarterly margins and shareholder returns that may be less negotiable. Similarly, post-growth possibilities are unlikely to look the same across global contexts and the diverse disciplinary formations that constitute HCI. Future inquiry might slice the HCI rhizome into other plateaus. 

Post-growth HCI cannot be delivered as a prescription. It is a molecular becoming requiring sustained collective efforts to cultivate alternatives within existing growth structures, recognize their recapture, and continually rework the conditions that enable them. Ursula K. Le Guin~\cite{UrsulaKL92:online}, when speaking of literature's capture by market logics, reminded us:
\begin{quote}
    ``We live in capitalism. Its power seems inescapable. So did the divine right of kings. Any human power can be resisted and changed by human beings.''
\end{quote}
The same holds true for growth in HCI, computing, and beyond. While the molar structures are powerful and pervasive, they are \textit{not} inevitable. Inhabiting them is needed to refuse the fantasy of a future moment of safety---a time when one can finally afford to slow down, resist, or care. Post-growth work must instead be practiced \textit{within} present constraints, through commitments that are partial, collective, and persistent. In a research culture seduced by the molar speed of solutionism, the act of staying with unresolved tensions---refusing their easy closure or instrumental resolution---emerges as one of the most consequential forms of resistance available to us~\cite{haraway2016staying}. It is within, and specifically against, these conditions of capture that post-growth can be cultivated patiently. 

\sharma{We now ask readers to sit with the paper and return to it alongside their own experiences and practices. We hope that each encounter opens different questions, challenges earlier understandings, and offers new ways of recognizing and negotiating growth's grip within HCI.} We return to the rhizome (\autoref{fig:rhizome_sketch}) as an invitation to cultivate possibilities without a predetermined destination, to sustain connections without demanding uniformity, and to recognize that beginnings can emerge anywhere. We end this paper by closing one chapter to open the collective work of learning how to stay and resist, of \textit{becoming otherwise}.

\begin{acks}
We acknowledge the ongoing struggles of communities across the world whose lives, livelihoods, and ecologies are threatened by economic and political orders organized around accumulation, extraction, and expansion. From the devastation wrought by wars to the ecological collapse unfolding, we recognize the deeply uneven distribution of the costs of what is often celebrated as economic progress. We stand in solidarity with those who continue to resist these conditions and sustain possibilities for living otherwise.

We express our gratitude to the many whose critical scholarship, intellectual generosity, and persistence in questioning dominant commitments have made our work possible. The intellectual spaces we inhabit today are, in part, the result of others' sustained efforts to contest established ways of knowing and doing, often at considerable personal and professional cost. This paper is a continuation of their collective efforts. We are grateful to our co-inquirers who remain unnamed in this paper, for sharing their time, experiences, struggles, and aspirations with us. We hope this work, in turn, contributes to cultivating the conditions in which others can imagine and practice more just, humane, and sustainable HCI.

We recognize that our scholarly practices are not entirely removed from the structures that perpetuate these injustices. We cannot continue to treat the suffering of communities and the destruction of ecologies as motivations for our research while leaving unquestioned the very conditions under which we produce, evaluate, and celebrate that research. We leave ourselves and the HCI community with a question: \textit{What does it mean for our field to continue to ``progress'' if the conditions that enable it undermine the possibilities of flourishing elsewhere?}

\end{acks}

%%%% section5_diss.tex ends here %%%%

\balance

\bibliographystyle{ACM-Reference-Format}
\bibliography{software,references}%% Commented by merge tool

\end{document}